\documentclass[a4paper,11pt]{article}
\usepackage[T1]{fontenc}
\usepackage{lmodern,amsmath,amssymb,amsthm,microtype,booktabs}
\usepackage[margin=29mm,top=27mm,bottom=27mm,headheight=14pt,headsep=11pt,footskip=27pt]{geometry}
\usepackage{fancyhdr,xcolor,tikz}
\definecolor{ink}{HTML}{1D4560}
\definecolor{quiet}{HTML}{4F606A}
\usepackage[colorlinks=true,linkcolor=ink,citecolor=ink,urlcolor=ink,
  pdfauthor={Saman Farhat},pdftitle={Maximin shares can require arbitrarily many extra copies},
  pdfsubject={Maximin shares, resource augmentation and ordinal guarantees}]{hyperref}
\newcommand{\logs}{\log_2^{*}}
\newcommand{\cost}{\operatorname{cost}}
\newcommand{\refdoi}[2]{\href{https://doi.org/#1}{\emph{#2}}}
\newcommand{\preprint}[2]{\href{https://arxiv.org/abs/#1}{\emph{#2}}}
\newcommand{\lhtext}[1]{{\normalfont\small\sffamily\color{quiet}#1}}
\fancypagestyle{opening}{\fancyhead{}}
\theoremstyle{definition}
\newtheorem{lemma}{Lemma}
\newtheorem{theorem}{Theorem}
\newtheorem{corollary}{Corollary}
\newtheorem{proposition}{Proposition}
\newif\ifprices
\pricestrue
\newif\ifcomparison
\comparisontrue

\definecolor{accent}{HTML}{9A481C}
\newcommand{\running}[1]{\fancyfoot[L]{\lhtext{#1}}}
\newcommand{\figline}[2]{\par\smallskip\refstepcounter{figure}\label{#1}%
\begin{minipage}{.975\linewidth}\small\textbf{Figure~\thefigure.} #2\end{minipage}\par}
\tikzset{edge/.style={line width=.68pt,draw=quiet},
active/.style={line width=1.15pt,draw=ink},
vertex/.style={circle,draw=ink,fill=white,inner sep=0pt,minimum size=5.4pt},
marknode/.style={circle,draw=ink,fill=ink,double=white,double distance=1.4pt,inner sep=0pt,minimum size=6pt}}
\newcommand{\opp}{\bar s}
\newcommand{\oth}{\bar{\imath}}
\newcommand{\topic}[1]{\par\smallskip\noindent\textbf{#1}\enspace}
\newcommand{\rowstyle}{\renewcommand{\arraystretch}{1.16}}
\begin{document}
\thispagestyle{opening}
\begin{center}
{\LARGE\bfseries Maximin shares can require\\[3pt]arbitrarily many extra copies\par}
\medskip
{\large Saman Farhat\par}
\smallskip
{\small Amirkabir University of Technology\\
Graduate Center of the City University of New York\\[2pt]
\href{mailto:saman.farhat@aut.ac.ir}{\texttt{saman.farhat@aut.ac.ir}}\qquad
\href{mailto:saman.farhat33@gc.cuny.edu}{\texttt{saman.farhat33@gc.cuny.edu}}\par}
\end{center}

\begin{abstract}
An agent's maximin share (MMS) is the most they can guarantee by dividing
the goods into one bundle per agent and choosing last. Can we give
everyone this much by copying one good? We show that no fixed number
of extra copies suffices, even if we may copy the same good repeatedly
for different agents.

For every sufficiently large \(n\), we divide \(n\) agents into two
nearly equal groups with additive valuations on \(3n\) goods. Both
groups rank the goods in the same order, allowing ties, and value
each good arbitrarily close to one third. Each group can divide the goods into \(n\) triples
worth exactly one apiece. Yet meeting all these shares requires
\(\Omega(\log^* n)\) extra copies, where \(\log^*\) is the iterated
logarithm. We adapt two competing trees from OpenAI's work on bin
packing to force more triples into one group than it has agents.

For every fixed integer \(h\ge1\), we also give examples where no
disjoint allocation meets the shares computed with \(n+h\) bundles.
When each agent has an MMS partition into triples, we prove an upper
bound of \(O(\log n)\) extra copies for the original shares, with
at most one extra copy per good.
\end{abstract}

\section{Introduction}

Two people divide a collection of indivisible goods. One makes two
bundles and the other chooses first. How much could each person
guarantee as the divider? With more people, can they all receive
that much in a single allocation?

Let \(N=\{1,\ldots,n\}\) be a set of \(n\ge2\) agents and \(M\) a set
of \(m\) goods. A bundle is a subset of \(M\). Each agent \(a\) has
nonnegative \emph{additive} values, so
\(u_a(B)=\sum_{g\in B}u_a(g)\). The agent's \emph{maximin share}
(MMS) is
\[
  \mu_a=\max_{M=B_1\sqcup\cdots\sqcup B_n}\ \min_{1\le j\le n}u_a(B_j).
\]
The bundles in a partition are disjoint and may be empty. A maximizing
partition is an \emph{MMS partition}. An \emph{MMS allocation} gives
each \(a\) a bundle \(A_a\) worth at least \(\mu_a\). Without copies
these bundles must be disjoint.

If \(n-1\) agents share a valuation, use their common MMS partition.
The remaining agent \(a\) can take a favorite bundle, worth at least
\(u_a(M)/n\ge\mu_a\)~\cite[Proposition~13]{bl}.

Budish~\cite[Definition~2]{budish} introduced the maximin share in
course allocation. A course could enroll more students than it had
seats~\cite[Section~III.C]{budish}. As Akrami et al.~\cite[Section~1.1]{akramioriginal}
observed, this implicitly allowed extra copies.

For every \(n\ge3\), Procaccia and Wang~\cite[Theorem~2.1 and Section~1.4]{pw}
gave instances with no disjoint MMS allocation. They asked whether
everyone could receive the share computed with \(n+1\) bundles. Akrami, Eden, Feldman, Fiat and Gal-Tzur~\cite[Sections~1.1
and~1.3]{akramioriginal} explicitly formulated the resource augmentation
problem for MMS. They asked whether one extra copy of a good always
suffices. Both questions have negative answers.

\clearpage

\subsection{What one copy can do}\label{sec:example}

Consider an example of Ezra and Garbuz~\cite[Theorem~2 and Section~3]{eg}.
There are four agents and eleven goods, named \(a\) through \(k\).
Two agents use the first row of the table and two use the second.
\[
\begin{array}{c@{\quad}rrrrrrrrrrr}
\toprule
 &a&b&c&d&e&f&g&h&i&j&k\\
\midrule
v_1 & 1&17&3&10&1&10&7&7&7&3&18\\
v_2 & 1&14&5&10&1&9&6&7&7&5&19\\
\bottomrule
\end{array}
\]
Each group can divide the goods into four bundles worth \(21\) apiece
to that group. Write \(abc\) for the bundle \(\{a,b,c\}\), and similarly
for the other bundles. The two partitions are
\[
 \begin{array}{c@{\qquad}cccc}
   v_1 & abc & def & ghi & jk\\
   v_2 & dgj & aek & bh  & cfi .
 \end{array}
\]
Both rows sum to \(84\). No partition into four bundles can have a
minimum above \(84/4=21\), so everyone's MMS is \(21\).

Give the first two bundles in the first row to the agents with
valuation \(v_1\), and the last two to those with valuation \(v_2\).
The recipients get
\[
        v_1(abc)=21,\quad v_1(def)=21,\quad
        v_2(ghi)=20,\quad v_2(jk)=24 .
\]
Only the agent holding \(ghi\) falls short, by one.
Could we move a good from \(jk\) to \(ghi\)? Even the cheaper of
\(j\) and \(k\) is worth five to the agent holding \(jk\), who can
spare only three. Ezra and Garbuz proved that even if we rearrange
all eleven goods, someone must get at most \(20\).

\textbf{Copying a good.}
Good \(a\) is worth one to the agent holding \(ghi\). Give that agent
a copy of \(a\), leaving the original in \(abc\). All four agents now
have at least \(21\).

In general, each agent can receive a good at most once. If \(k_g\)
agents receive good \(g\), one can take the original and each of the
others needs a copy. For an allocation \(A=(A_a)_{a\in N}\) the total
number of extra copies is~\cite[Definition~2.5]{akrami}
\[
  \cost(A)=\sum_{g\in M}\max\{0,k_g-1\}.
\]
We always compute the shares on the original goods.

\textbf{Dividing into more bundles.}
Now take away the copy and ask each of the four agents to compute a
share using five bundles. All values are integers, so each share is
at most \(\lfloor84/5\rfloor=16\). Both groups can attain \(16\).
The first group can use
\(b,k,dcj,fg,hiae\), and the second can use \(k,bae,dg,fh,cij\).
The allocation giving \(21,21,20,24\) already meets these new shares.

More generally, for an integer \(r\ge n\), agent \(a\)'s
\emph{1-out-of-\(r\) maximin share} is
\[
 \mu_a^{(r)}
  =\max_{M=B_1\sqcup\cdots\sqcup B_r}\ \min_{1\le j\le r}u_a(B_j).
\]
There are still \(n\) recipients. Only the number of bundles in the
calculation has changed. Merging any two bundles cannot lower the
minimum value, so \(\mu_a^{(r+1)}\le\mu_a^{(r)}\) and
\(\mu_a^{(n)}=\mu_a\).

To see why this guarantee is called \emph{ordinal}~\cite[Section~1]{hss},
consider a proposed bundle \(B\). It falls short of \(\mu_a^{(r)}\)
exactly when \(a\) can divide \(M\) into \(r\) bundles, all strictly
preferred to \(B\). This test uses only the ranking of bundles.

\clearpage
\subsection{Why triples matter}

Write \(\logs n\) for the number of times we must apply \(\log_2\) to
\(n\) to reach one or less. A \emph{triple} is a bundle of three goods.
In the four-agent example, one copy and one extra bundle each
sufficed. Our construction makes both numbers grow with \(n\).

\begin{theorem}\label{thm:main}
For every \(\varepsilon>0\) and every integer \(n\) with \(\logs n\ge6\),
there is an instance with \(n\) agents and \(3n\) goods. The agents form
two groups of sizes \(\lfloor n/2\rfloor\) and \(\lceil n/2\rceil\),
with additive valuations \(v_1\) and \(v_2\), respectively.
Both valuations give each good a positive rational value within
\(\varepsilon\) of \(1/3\). For each \(i=1,2\), the goods admit a
partition \(\Pi_i\) into \(n\) triples worth exactly one each under
\(v_i\). Everyone's MMS is one. Every MMS allocation uses at least
\[
                    \frac{\logs n-3}{444}
\]
extra copies, even if we may copy the same good for different agents
as often as needed.
\end{theorem}

Each partition guarantees one, and the average \(v_i(M)/n=1\)
rules out a higher guarantee. Section~\ref{sec:plan} outlines the proof
of the copy bound. Sections~\ref{sec:lists}--\ref{sec:size} give the details.

\textbf{How many agents fall short?}
Suppose a disjoint allocation leaves one agent below one. Take back
that agent's bundle and give them a triple from their group's partition.
Copy the goods in it that are already in use. This costs at most
three copies and leaves every other bundle intact.

If \(k\) agents fall short, repeat this for all \(k\), copying a
good again if necessary. Theorem~\ref{thm:main} gives
\begin{equation}\label{eq:people}
  3k\ge \frac{\logs n-3}{444},
  \qquad\text{so}\qquad k\ge\frac{\logs n-3}{1332}.
\end{equation}

\textbf{Why start with more agents?}
Take \(\varepsilon<1/15\). Any partition of \(3n\) goods into \(n+1\)
bundles has a bundle of at most two goods, worth less than \(4/5\).
Every triple is worth more than \(4/5\), so any division into triples
meets the new shares. To keep the target at one, start with \(n+1\)
agents and \(3(n+1)\) goods. Remove one agent and keep the goods.

\begin{corollary}\label{cor:ordinal}
Fix \(\varepsilon>0\). Let \(n\ge2\) and \(h\ge0\) be integers and put
\(r=n+h\). If \(\logs r\ge6\) and \(1332h<\logs r-3\), there are
\(n\) agents and \(3r\) goods for which no disjoint allocation gives
each agent the \(1\)-out-of-\(r\) share. The agents form two groups of sizes
\(\lfloor n/2\rfloor\) and \(\lceil n/2\rceil\). Each group has a common
additive valuation that gives every good a positive rational value
within \(\varepsilon\) of \(1/3\). Every agent's \(1\)-out-of-\(r\)
share is one.
\end{corollary}

\begin{proof}
Keep any \(n\) of the \(r\) agents in Theorem~\ref{thm:main}
and all the goods. Their \(r\)-bundle shares are still one.
If \(c\) copies suffice for them, give a triple to each of the \(h\)
absent agents. This meets all \(r\) shares with at most \(c+3h\) copies.
Thus
\begin{equation}\label{eq:both}
                    c+3h\ge\frac{\logs r-3}{444}.
\end{equation}
Since \(1332h<\logs r-3\), inequality~\eqref{eq:both} forces
\(c>0\) for every choice of recipients. In particular we may keep
\(\lfloor n/2\rfloor\) from the first group and \(\lceil n/2\rceil\)
from the second.
\end{proof}

For every fixed \(h\), the hypotheses hold for all sufficiently large
\(n\). The choice \(h=1\) answers the question of Procaccia and Wang.
Even \(h=\lfloor(\logs n-4)/1332\rfloor\) works for large \(n\), since
\(1332h\le\logs n-4<\logs(n+h)-3\).

\clearpage
\fancyfoot[L]{\lhtext{Related work}}
\section{Related work and examples}\label{sec:related}
\subsection{What can everyone receive without copies?}

If everyone shared agent \(a\)'s values, the largest common guarantee
would be \(\mu_a\). This is the specialization of Moulin's unanimity
welfare function~\cite{moulin92}; see also~\cite{moulin90}.
Hill's partition theorem~\cite{hill} bounds this guarantee in terms of
\(n\), the total value and the largest item value.

\textbf{Few goods.}
Kurokawa, Procaccia and Wang~\cite[Theorem~2.1]{kpw} gave
counterexamples with at most \(3n+4\) goods. Feige,
Sapir and Tauber~\cite[Theorem~2]{fst} proved existence whenever
\(m\le n+5\). For three agents, this covers eight goods. With nine
goods, every allocation in their sharp example leaves some agent
at most \(39/40\) of their share~\cite[Theorems~1 and~3]{fst}.
For \(n\ne3\), Hummel~\cite[Theorem~2]{hummel} proved existence
whenever \(m\le n+6\). Thus ten goods always admit an MMS allocation
for four agents. The example in Section~\ref{sec:example} uses eleven.

Feige~\cite[Theorem~1]{few} proved that for some constant \(c>0\)
and all sufficiently large \(n\), every instance with at most
\(n+c\log n\) goods admits an MMS allocation.
Ezra and Garbuz~\cite[Theorem~1]{eg} gave counterexamples with
\(n+O(\log n)\) goods. Thus the smallest number of goods in a
counterexample is \(n+\Theta(\log n)\).

\textbf{Two valuations.}
Feige, Sapir and Tauber~\cite[proof of Theorem~14]{fst} already
gave counterexamples with two groups of nearly equal size.
Each group's list of values can contain many different numbers.
If each agent uses only two numbers to value goods, an MMS
allocation always exists, even if the two numbers vary across
agents~\cite[Theorem~1]{zhang}.

\textbf{A fraction of each share.}
For \(0\le\alpha\le1\), an \(\alpha\)-MMS allocation gives each
agent \(a\) value at least \(\alpha\mu_a\). In Section~\ref{sec:example}
we could give everyone \(20/21\) of their share, and no larger
fraction would work there. What fraction can we promise everyone,
regardless of the instance?

Procaccia and Wang~\cite[Theorem~3.1]{pw} proved a \(2/3\) guarantee.
Ghodsi et al.~\cite{ghodsi} raised it to \(3/4\).
Garg and Taki~\cite{gt} and Akrami et al.~\cite{agst} obtained
improvements above \(3/4\) that shrink as \(n\) grows. Akrami and
Garg~\cite{ag} gave a fixed improvement to \(3/4+3/3836\).
Heidari et al.~\cite{heidari} reached \(10/13\), and Huang and
Zhou~\cite[Theorem~8.1]{hz} gave a strongly polynomial algorithm
achieving \(7/9\). With just two valuations, Shahkar and
Garg~\cite{sg} guarantee \(4/5\). For three agents with arbitrary
additive valuations, Feige and Norkin~\cite[Theorem~12]{fn} guarantee
\(11/12\).

\textbf{Many agents.}
Feige and Grinberg~\cite[Theorem~1.2]{fglimit} and, independently,
Lin et al.~\cite[Theorem~3.1]{lin} proved that for each fixed
\(0<\gamma<1\), a \((1-\gamma)\)-MMS allocation always exists once
\(n\) is large enough, regardless of the number of goods. The required
number of agents depends on \(\gamma\).

How fast can the loss decrease? Ezra and Garbuz~\cite[Theorem~1]{eg}
gave examples forcing a relative loss of \(\Omega(1/\log^2 n)\).
Feige and Grinberg~\cite[Theorem~1.1]{shortfall} showed that for every
sufficiently large \(n\) some instances force a loss of at least a
constant times \(1/\log n\). Section~\ref{sec:close} compares the cost of repairing these examples.

\textbf{A guarantee after other agents choose.}
Agent \(a\)'s \emph{residual maximin share} is the largest \(t\) such
that, after removing any \(k<n\) disjoint bundles each worth less
than \(t\), the agent can divide what remains into \(n-k\) bundles
each worth at least \(t\). Taking \(k=0\) gives \(t\le\mu_a\).
Feige~\cite[Definition~1 and Observation~3]{rmms} showed that everyone
can receive their residual share simultaneously.

\clearpage
\subsection{Copy bounds for exact and approximate shares}\label{sec:bounds}

\textbf{Exact shares with additive valuations.}
Barman, Rammohan and Sethia~\cite[Theorem~3.9]{brs} proved that
one extra copy \emph{per good} suffices. Akrami et al.~\cite[Section~1.2]{akrami}
asked whether one copy \emph{in total} suffices. Each bound in the
table allows at most one extra copy of each good.

\begin{center}
\small
\renewcommand{\arraystretch}{1.32}
\begin{tabular}{@{}ll@{}}
\toprule
Sufficient number of extra copies & Source\\
\midrule
\(n-2\) & Akrami et al.~\cite[Theorem~3.6]{akrami}\\
\(\lfloor m/3\rfloor(1+o(1))\) & Akrami et al.~\cite[Corollary~3.12]{akrami}\\
\(O\bigl(m\sqrt{(\log n)/n}\bigr)\) & Ezra and Garbuz~\cite[Corollary~6.1]{ezra}\\
\(n-3\) for \(n\ge4\) & Ma and Wu~\cite[Theorem~A.1]{ma}\\
\(O(m\log^2 n/n)\) & Feige and Grinberg~\cite[Corollary~6.2]{fg}\\
\bottomrule
\end{tabular}
\end{center}
Thus one copy suffices for three agents by Akrami et al.\ and for
four by Ma and Wu. For large \(n\), the number of goods matters.
If \(m=3n\), the last bound gives \(O(\log^2 n)\) copies. If \(m=n^2\),
the \(n-3\) bound is better.

The three bounds involving \(m\) use the following argument of
Akrami et al.~\cite[Lemma~3.10]{akrami}. Suppose any \(k\) agents can receive
their original shares without copies, where \(n/2\le k<n\). Do this
for some \(k\) agents. Keep the \(n-k\) bundles with the fewest goods.
Together they use at most \(m(n-k)/k\) goods, by averaging. Now
use all of \(M\) to serve the \(k\) agents who hold no bundle. Only
goods in the kept bundles can need a copy, and each needs at most
one. Why does it matter that we can serve \emph{any} \(k\) agents?

For example, the bound \(4\lceil n/3\rceil\) in
Section~\ref{sec:ordinal} lets any six of eight agents receive
their eight-bundle shares. Keep the two smallest of the six
bundles, using at most \(m/3\) goods. The next six recipients
are the two agents we left out and the four who gave back their
bundles. Which four give back their bundles depends on the
first allocation.

\textbf{What if we can choose whom to serve?}
Akrami et al.~\cite[Section~1.1]{akrami} observed that if \(c\) copies
suffice, we can serve at least \(n-c\) agents without them. For each
good in use, designate one recipient to keep it. Set aside the
bundle of anyone who would lose a good. This costs at most \(c\)
bundles. Those left are disjoint and still meet their recipients'
shares. Which agents remain depends on the allocation. An ordinal
guarantee lets us prescribe their names in advance
(Section~\ref{sec:subset}).

Write \(k_{\min}\) for the minimum number of agents who fall short
in a disjoint allocation and \(c_{\min}\) for the minimum number
of copies needed to meet all shares. We just proved \(k_{\min}\le c_{\min}\). If each agent
can name a triple worth at least their share, the argument
for~\eqref{eq:people} also gives the upper bound in
\[
                    k_{\min}\le c_{\min}\le3k_{\min}.
\]
For this upper bound we may need to copy a good more than once.

\textbf{A fraction of each share.}
For additive valuations, Akrami et al.~\cite[Theorems~4.2 and~4.3]{akrami}
guarantee \(6/7\) of each share with \(\lfloor n/2\rfloor\) copies,
and \(4/5\) with \(\lfloor n/3\rfloor\) copies for \(n>5\). Again,
each good is copied at most once.

A valuation \(u\) is \emph{subadditive} if \(u(B\cup C)\le u(B)+u(C)\) for any
bundles \(B,C\).
Seddighin and Seddighin~\cite{ss} give everyone half their MMS with
each good going to \(O(\log\log n)\) agents. They use these overlapping
bundles to construct disjoint ones. Feige~\cite[Corollary~6]{multi}
improved this step to give everyone an \(\Omega(1/\log\log n)\)
fraction of their share without copies.

\clearpage
\subsection{How many bundles should the divider make?}\label{sec:ordinal}

Suppose an agent values \(n\) goods at one apiece and one other good
at \(x\), where \(0\le x\le1\). With \(n\) bundles the agent can put
one unit good in each. Some bundle must be a singleton or empty, so
the share is exactly one. With \(n+1\) bundles the best the agent
can do is put each good on its own. Thus
\[
                  \mu_a^{(n)}=1,\qquad \mu_a^{(n+1)}=x.
\]
One more bundle can leave the share unchanged or reduce it all the
way to zero. Ezra and Garbuz~\cite[Section~1.3]{ezra} give the example
with just the \(n\) unit goods.

\textbf{Where \(n+1\) came from.}
In Budish's course allocation model~\cite[Definition~5 and Theorem~2]{budish},
each student chooses a favorite affordable schedule. Under the
conditions of his theorem, each budget covers at least \(1/(n+1)\)
of the total price of all seats. In the student's best division into
\(n+1\) bundles, at least one bundle costs no more than that. The
chosen schedule is at least as good. But a course can end up with
more students than seats.

Procaccia and Wang~\cite[Section~1.4]{pw} asked in 2014 whether
everyone can receive this guarantee with additive valuations and
no extra goods. They reported a positive answer for three agents.
Kurokawa, Procaccia and Wang~\cite[Section~1.4]{kpw} repeated the
question in 2018. For four agents, Schwerdtfeger~\cite[Theorem~1]{schwerdtfeger}
proved that five bundles suffice.

\textbf{Bounds for any number of agents.}
Each row gives a sufficient number \(r\) of bundles for all \(n\)
agents to receive their \(1\)-out-of-\(r\) shares without copies.
Smaller values of \(r\) give at least as strong a guarantee.
\begin{center}
\small
\renewcommand{\arraystretch}{1.34}
\begin{tabular}{@{}ll@{}}
\toprule
Number of bundles \(r\) & Source\\
\midrule
\(2n-2\) & Aigner-Horev and Segal-Halevi~\cite[Theorem~1.8]{ah}\\
\(\lceil 3n/2\rceil\) & Hosseini and Searns~\cite[Corollary~2]{hs}\\
\(\lfloor 3n/2\rfloor\) & Hosseini, Searns and Segal-Halevi~\cite[Theorem~1]{hss}\\
\(4\lceil n/3\rceil\) & Akrami, Garg, Sharma and Taki~\cite[Theorem~1]{ordinal}\\
\(n+O(\sqrt{n\log n})\) & Ezra and Garbuz~\cite[Corollary~1.1]{ezra}\\
\(n+O(\log^2 n)\) & Feige and Grinberg~\cite[Theorem~2.1]{fg}\\
\bottomrule
\end{tabular}
\end{center}
The table records existence results. For example, Hosseini,
Searns and Segal-Halevi~\cite[Theorem~2]{hss} give a polynomial-time
algorithm for \(\lceil3n/2\rceil\) bundles. Their existence proof
saves one bundle when \(n\) is odd.

Rounding matters for small \(n\). At \(n=4\), the third row gives
six bundles and the fourth gives eight. At \(n=12\) they give
eighteen and sixteen. The last two rows show that the number of
extra bundles can grow more slowly than \(n\). Corollary~\ref{cor:ordinal}
shows that it must still grow at least as fast as \(\logs n\), up
to a constant factor.

\textbf{What if the divider keeps several bundles?}
Babaioff, Nisan and Talgam-Cohen~\cite{bntc} let an
agent partition the goods into \(r\) bundles and keep the worst
\(\ell\) of them, where \(1\le\ell\le r\). For additive values the
agent maximizes the sum of the \(\ell\) smallest bundle values.
This gives the \(\ell\)-out-of-\(r\) share. For instance, if three
goods are worth \(1,2,3\), separating them gives a \(2\)-out-of-\(3\)
share of three. The agent loses a bundle worth at least three
in every partition, since some bundle contains the most valuable good.

Hosseini, Searns and Segal-Halevi~\cite[Theorem~1 and Section~6]{hss}
proved that \(r=\lfloor(\ell+1/2)n\rfloor\) suffices and asked
whether \(r=\ell n+1\) always suffices. Our counterexample answers
their question for \(\ell=1\). It leaves the cases \(\ell\ge2\)
undecided.

\clearpage
\subsection{Copies beyond additive valuations}\label{sec:augmentation}

If twenty-one students enroll in a course with twenty seats, the
registrar must find one more seat in that course. An empty seat
in a different course may be of no use to any of them.

Budish~\cite[Definition~1 and Section~III.C]{budish} defines
\emph{market-clearing error} as the Euclidean norm of adjusted excess
demand: enrollment minus capacity for a positive-price course, and
the positive part of that difference for a free course.
Akrami et al.~\cite[Section~1.1]{akramioriginal} traced copying goods
to this allowance for excess enrollment. They asked how many copies
suffice and how often one good may need copying. In Gafni et al.'s
model~\cite{gafni}, the supply of each good is fixed in advance.

\textbf{Counting all uses of the goods.}
In contemporaneous work, Barman, Rammohan and Sethia~\cite[Section~1]{brs}
studied adjusted supply with the original shares as the target. They
bound the total number of goods assigned, counting every occurrence. For any
allocation \(A\),
\[
  \underbrace{\sum_{a\in N}|A_a|}_{\text{occurrences}}
     =\underbrace{\vphantom{\sum_{a\in N}}\Bigl|\bigcup_{a\in N} A_a\Bigr|}_{\text{different goods used}}
      +\underbrace{\vphantom{\sum_{a\in N}}\cost(A)}_{\text{extra copies}}.
\]
When the total number of occurrences equals \(m\), the number of
extra copies equals the number of unused goods.

\textbf{A bound for all monotone valuations.}
We can use the same definition of MMS when agents give values
directly to bundles. A valuation is \emph{monotone} if adding a good
never lowers a bundle's value. For these valuations Barman,
Rammohan and Sethia~\cite[Theorem~3.1]{brs} give everyone their MMS
using at most \(m\) occurrences in total, with each good going to
\(O(\log m)\) agents.

To bound the number of extra copies, Akrami
et al.~\cite[Proposition~3.3]{akrami} let each agent independently
choose one of the \(n\) bundles in their own MMS partition, uniformly
at random. Each good goes to one agent on average, and the chance
that nobody gets it is \((1-1/n)^n\). The identity above now gives
\[
 \mathbb E[\cost(A)]=m-m\bigl(1-(1-1/n)^n\bigr)=m(1-1/n)^n .
\]
Some choice costs at most this much. Akrami et al.~\cite[Theorem~3.4]{akrami}
also give simultaneous bounds of \(m/e\) on the total and
\(O(\log m/\log\log m)\) on the number of extra copies of any one good.

\textbf{When the bound is tight.}
An \emph{XOS} valuation is the maximum of a finite collection of
additive valuations. In the example of Akrami et al.~\cite[Theorem~3.1]{akrami},
the goods are the \(n^n\) strings of length \(n\) over
\(\{1,\ldots,n\}\). Agent \(i\) groups strings by their \(i\)th
letter. For each possible letter, count how many strings in the
bundle have that letter in position \(i\). The largest of these
\(n\) counts is the agent's value. Each count is additive.
The \(n\) groups form an MMS partition with share \(n^{n-1}\).
Reaching it requires a whole group of strings.

Keep just one such group per agent. This cannot increase the cost. The string of the agents' chosen letters
goes to everyone. Exactly \((n-1)^n\) strings go
unused, since they must avoid the chosen letter in each position.
There are \(n^n\) occurrences, so the allocation needs exactly
\((n-1)^n\) extra copies, attaining the bound. One good needs \(n-1\) extra copies, of
order \(\log m/\log\log m\) for \(m=n^n\). Barman, Rammohan and
Sethia~\cite[Theorem~3.10]{brs} also obtained a lower bound of this
order on the number of recipients of a single good.

A valuation is \emph{submodular} if the gain from adding a good
cannot increase as a bundle grows. Akrami et al.~\cite[Proposition~3.14]{akrami}
show that \(n-1\) copies can be necessary even then.
Appendix~\ref{sec:grid} compares three valuations on the same goods.

\clearpage
\subsection{Which agents must we be able to serve?}\label{sec:subset}

An ordinal guarantee has a second interpretation. Suppose \(r\)
people have already computed their shares and we can serve only
\(n\) of them. If we may prescribe \emph{any} \(n\) names, the
guarantee we need is exactly the \(1\)-out-of-\(r\) guarantee for
\(n\) agents. See Proposition~1 of~\cite{hs} and Lemma~1 of~\cite{ordinal}.
In one direction discard the other agents but keep all the goods.
In the other, add \(r-n\) agents and prescribe the original \(n\).

What if we can choose the names ourselves? Feige and
Grinberg~\cite[Theorem~1.1]{fg} allow this choice but ask for the
higher \(n\)-bundle shares. Appendix~\ref{sec:selection} works out
both questions on eleven goods and relates them to lotteries.

\subsection{How the lower bound works}\label{sec:plan}

Two partitions can look incompatible for an uninteresting reason.
Place \(n^2\) goods in a square. A row of one partition meets every
column of the other. If every good is worth one, everyone will
happily take a row. A proof must control the other bundles the
agents will accept, even when they break up both partitions.

Our running example has 174 goods and two groups of 29 agents.
Each group has a partition into 58 triples. We arrange that in any
disjoint allocation meeting every share, \emph{at least 30} triples
would need recipients from one group. Which group depends on the
allocation. One copy will be enough to repair this particular example.

Here is how we make the count survive more copies. A pair of trees
from OpenAI's bin packing construction~\cite[Lemma~2.1]{openai}
forces one of two classes of triples to use almost the entire supply
of certain goods. On the other side, three classes of triples then
have to compete for recipients in the same group. The trees determine
\emph{which goods are left}. The values we give the remaining goods
determine \emph{who can use them}.

\begin{center}
\renewcommand{\arraystretch}{1.25}
\begin{tabular}{@{}lp{.705\linewidth}@{}}
\toprule
Where to read & Question\\
\midrule
Sections~\ref{sec:packing}--\ref{sec:trees} & What happens when two trees share a quota?\\
Sections~\ref{sec:toy}--\ref{sec:index} & How does one choice of a good affect many recipients?\\
Sections~\ref{sec:lists}--\ref{sec:parts} & How can each group make a partition of the entire set?\\
Sections~\ref{sec:loss}--\ref{sec:size} & How many copies does a joint allocation require?\\
Sections~\ref{app:order}--\ref{app:round} & When can we satisfy everyone with \(O(\log n)\) copies?\\
\bottomrule
\end{tabular}
\end{center}

\topic{A second question about copies.}
Suppose all agents write their values in decreasing order.
Can we treat the goods of rank \(j\) as one shared good and convert
the answer back? Bouveret and Lema\^{i}tre~\cite[Proposition~14]{bl}
showed this without copies. Akrami et al.~\cite[Sections~1.1 and~4.1]{akrami}
asked whether the reduction works with copies. Proposition~\ref{prop:order}
answers yes. It also gives a common ranking in our lower bounds,
with ties allowed. Together with a rounding argument it gives
\(O(\log n)\) copies when every agent has an MMS partition into triples.
Sections~\ref{app:order}--\ref{app:round} can be read independently
of the construction.
\clearpage

\running{Bin packing and allocation}
\section{Bin packing and maximin shares}\label{sec:packing}

\subsection{The two programs for bin packing}
A finite set \(I\) contains distinct items. Each item \(i\) has a
rational size \(s_i\in(0,1]\). A bin has capacity one. We want to
partition \(I\) into as few bins as possible. The possible contents
of a nonempty bin are called \emph{configurations}. They form the set
\[
 \mathcal C=\left\{C\subseteq I:\ C\ne\varnothing,\ 
                                \sum_{i\in C}s_i\le1\right\}.
\]
For every \(C\in\mathcal C\), let \(x_C=1\) if we use that configuration
and \(x_C=0\) otherwise. The minimum number of bins is
\begin{equation}\label{eq:pack}
 \begin{aligned}
 \mathrm{OPT}(I)=\min\quad &\sum_{C\in\mathcal C}x_C\\
 \text{subject to}\quad &\sum_{C\in\mathcal C:\,i\in C}x_C\ge1
                                             &&(i\in I),\\
 & x_C\in\{0,1\} &&(C\in\mathcal C).
 \end{aligned}
\end{equation}
Why is the first constraint an inequality? An item that occurs in
two chosen bins can be removed from either one. Removing items
never violates a capacity constraint. After keeping one occurrence
of each item, discard any empty bins. Conversely, the bins in a
packing give a feasible solution of~\eqref{eq:pack}.

In the fractional program \(x_C\) is a weight. It contributes \(x_C\)
toward the coverage of \emph{each} item of \(C\), at a cost of \(x_C\)
in all. Write
\[
 \mathrm{LP}(I)=\min\left\{\sum_{C\in\mathcal C} x_C:
          \ x\in\mathbb R_{\ge0}^{\mathcal C},\
          \sum_{C\in\mathcal C:\,i\in C} x_C\ge1\quad(i\in I)\right\}.
\]
Take three items \(a,b,c\) of size \(1/2\) each. Two fit together,
so two bins suffice and one cannot suffice. Here is a fractional
solution. The omitted singletons all have weight zero.

\begin{center}
\renewcommand{\arraystretch}{1.12}
\begin{tabular}{@{}cc@{\qquad}ccc@{}}
\toprule
 & &\multicolumn{3}{c}{Contribution to coverage}\\
\cmidrule(l){3-5}
Configuration & Weight & \(a\) & \(b\) & \(c\)\\
\midrule
\(\{a,b\}\)&\(1/2\)&\(1/2\)&\(1/2\)&0\\
\(\{a,c\}\)&\(1/2\)&\(1/2\)&0&\(1/2\)\\
\(\{b,c\}\)&\(1/2\)&0&\(1/2\)&\(1/2\)\\
\midrule
Total&\(3/2\)&1&1&1\\
\bottomrule
\end{tabular}
\end{center}
Summing the three coverage constraints gives a lower bound of \(3/2\)
on the cost, since a column of the program covers at most two items.

\textbf{Could a weight exceed one?}
Suppose \(x_{\{a,b\}}=1.7\). Lower it to one. Coverage of \(a\)
falls by \(0.7\), but the pair alone still supplies one unit. The
other terms are nonnegative. The same holds for \(b\), and nothing
changes for \(c\). Thus imposing \(x_C\le1\) on every configuration
preserves the optimum.

\clearpage
\subsection{Can one extra bin account for rounding?}

Classically, items of the same size are grouped together.
If there are \(m_s\) items of size \(s\), a pattern specifies
nonnegative integers \(a_s\) satisfying \(\sum_s s a_s\le1\).
The pattern can specify more than \(m_s\) items of a size.
A weight \(z\ge0\) on it supplies \(a_sz\) toward the demand \(m_s\).
Let \(\mathrm{LP}_{\rm type}\) minimize the sum of weights over all
covers of these demands. The Modified Integer Round-Up Conjecture
asked whether
\[
       \mathrm{OPT}(I)\le\lceil\mathrm{LP}_{\rm type}(I)\rceil+1 .
\]
OpenAI~\cite[Definition~1.1 and Theorem~1.2]{openai} proved that for
each integer \(c\ge0\) there are an instance and an integer \(B\) with
\[
       \mathrm{LP}_{\rm type}(I)=\mathrm{LP}(I)=B,\qquad
       \mathrm{OPT}(I)>B+c .
\]
Even when both fractional optima are integers, their difference
from the number of bins needed can be arbitrarily large.

\subsection{What is the analogous fractional allocation?}

For agent \(a\), let \(\mathcal A_a=\{S\subseteq M:u_a(S)\ge\mu_a\}\).
The variable \(x_{a,S}\) records whether \(a\) gets \(S\). Let \(y_g\)
count the copies of \(g\) beyond the original. Our minimum cost is
\begin{equation}\label{eq:give}
\begin{aligned}
  \min\quad&\sum_{g\in M}y_g\\
  \text{subject to}\quad
     &\sum_{S\in\mathcal A_a}x_{a,S}=1 &&(a\in N),\\
     &\sum_{a\in N}\ \sum_{S\in\mathcal A_a:\, g\in S}x_{a,S}\le 1+y_g
                       &&(g\in M),\\
     &x_{a,S}\in\{0,1\} &&(a\in N,\ S\in\mathcal A_a),\\
     &y_g\in\mathbb Z_{\ge0} &&(g\in M).
\end{aligned}
\end{equation}
Allow all variables to be nonnegative reals. For each agent put
weight \(1/n\) on each bundle of their own MMS partition, combining
the weights of repeated empty bundles. The weights sum to one for
that agent. Each good occurs once per partition. Across the \(n\)
agents its total use is exactly \(n(1/n)=1\). Thus \(y_g=0\) for every
good is feasible. The fractional optimum is always zero.

\begin{center}\small
\renewcommand{\arraystretch}{1.27}
\begin{tabular}{@{}lll@{}}
\toprule
&Bin packing&MMS allocation\\
\midrule
One choice&Contents of a bin&One agent's bundle\\
Fractional solution&Weights covering every item&Weights from individual partitions\\
Integral solution&Pack each item once&Give each agent one bundle\\
Extra resource&Bins above the rounded bound&Copies beyond the original supply\\
Does one suffice?&No~\cite{openai}&No (Theorem~\ref{thm:main})\\
\bottomrule
\end{tabular}
\end{center}

There is a further constraint on an MMS example. Each agent
alone must be able to exhibit \(n\) \emph{disjoint} acceptable
bundles. A fractional solution on its own cannot establish this.
With a single valuation, one such partition would serve everyone.

\clearpage

\running{The competing trees}
\section{Two trees sharing the same quotas}\label{sec:trees}

\subsection{Where should we put a single mark?}

In a rooted tree the \emph{depth} of a vertex is its distance in
edges from the root. Neighbors one level farther from the root are
its children, and it is their parent. A leaf has no children.
We may mark any vertices except the root. A \emph{quota} \(p_k\)
allows at most \(p_k\) marked vertices at depth \(k\). Our aim is
to put a mark on every path from the root to a leaf.

Take a root \(o\) with one child \(a\), which in turn has two leaves
\(v,w\). A mark at \(v\) helps just one path. A mark at \(a\) helps
both. Either choice costs a single mark at the corresponding depth.

\begin{center}
\begin{tikzpicture}[x=1cm,y=1cm,font=\small]
\foreach \x/\markA/\markB/\legend in {0/0/0/No marks,4.7/0/1/One path covered,9.4/1/0/Both paths covered}{
\begin{scope}[shift={(\x,0)}]
\draw[edge] (0,2)--(0,1)--(-1.06,0) (0,1)--(1.06,0);
\ifnum\markA=1 \draw[active] (0,2)--(0,1)--(-1.06,0) (0,1)--(1.06,0);\fi
\ifnum\markB=1 \draw[active] (0,2)--(0,1)--(-1.06,0);\fi
\node[vertex,label=right:\(o\)] at (0,2) {};
\node[vertex,label=right:\(a\)] at (0,1) {};
\node[vertex,label=left:\(v\)] at (-1.06,0) {};
\node[vertex,label=right:\(w\)] at (1.06,0) {};
\ifnum\markA=1 \node[marknode] at (0,1) {};\fi
\ifnum\markB=1 \node[marknode] at (-1.06,0) {};\fi
\node[font=\sffamily\small,text=ink] at (0,-.57) {\legend};
\end{scope}}
\end{tikzpicture}
\end{center}

Now take two copies of this tree. Use subscripts for the two trees.
Set \(p_1=p_2=1\). On its own either tree can mark its parent \(a_s\)
and leave the second quota unused. What if the quotas are shared?

\begin{center}
\begin{tikzpicture}[x=1cm,y=1cm,font=\small]
\foreach \x/\s in {0/1,4.6/2}{
\begin{scope}[shift={(\x,0)}]
\draw[edge] (0,2)--(0,1)--(-1.12,0) (0,1)--(1.12,0);
\ifnum\s=1 \draw[active] (0,2)--(0,1)--(-1.12,0) (0,1)--(1.12,0);\else
\draw[accent,line width=1.3pt,dashed] (0,2)--(0,1)--(1.12,0);\fi
\node[vertex,label=right:\(o_{\s}\)] at (0,2) {};
\node[vertex,label=right:\(a_{\s}\)] at (0,1) {};
\node[vertex,label=left:\(v_{\s}\)] at (-1.12,0) {};
\node[vertex,label=right:\(w_{\s}\)] at (1.12,0) {};
\ifnum\s=1 \node[marknode] at (0,1) {};\else \node[marknode] at (-1.12,0) {};\fi
\end{scope}}
\draw[quiet!40] (6.6,-.2)--(6.6,2.25);
\node[anchor=west] at (7,1) {\begin{tabular}{@{}ccc@{}}
Depth & Quota & Mark\\\midrule
1 & 1 & \(a_1\)\\[3pt]
2 & 1 & \(v_2\)
\end{tabular}};
\end{tikzpicture}
\figline{fig:twotrees}{The double circles use up the two quotas. The dashed path to \(w_2\) has no mark.}
\end{center}

We could exchange the two trees, or mark \(w_2\) instead of \(v_2\).
No choice works. At least one parent must be unmarked. Both its
leaves would then need marks, and there is room for only one at
depth two.

\subsection{Can we ask for many marks on each path?}

Suppose each tree, taken alone, needs to put two marks on every
path. We could simply raise the second quota to two. But now the
first tree could mark its parent and the second could mark both
leaves. No path would be missed. To keep the conflict while raising
the separate guarantee, we need to change the trees themselves.

\clearpage
\begin{lemma}[Competing trees, {\cite[Lemma~2.1]{openai}}]\label{lem:trees}
For every integer \(d\ge1\) there are two finite rooted trees \(T_1,T_2\)
whose leaves all have the same depth \(h_*\ge1\), and positive integer
quotas \(p_1,\ldots,p_{h_*}\), with the following properties.
\begin{enumerate}\setlength{\itemsep}{2pt}
\item On either tree alone we can mark at most \(p_k\) vertices at
each depth \(k\ge1\) and put at least \(d\) marks on every path from
the root to a leaf.
\item If we mark at most \(p_k\) vertices at each depth \(k\ge1\)
across both trees together, some path from a root to a leaf contains
no mark.
\end{enumerate}
\end{lemma}

For \(d=100\), we could take half of each separate marking if marks
were divisible. Each path would receive at least 50 and each shared
quota would be respected. With whole marks, some path gets zero.
Appendix~\ref{app:trees} constructs the trees we use.

\subsection{Why this conflict matters in bin packing}

A \emph{vertex cover} of a graph is a set of vertices that meets every
edge. Join every pair of four vertices. If we give each vertex weight
\(1/2\), each edge gets weight one from its two endpoints. The total
weight is two. Yet choosing two vertices leaves one edge uncovered.

\begin{center}
\begin{tikzpicture}[font=\small]
\foreach \sx/\mode/\legend in {0/0/Weight two,4.65/1/Two selected,9.3/2/Three selected}{
\begin{scope}[shift={(\sx,0)}]
\foreach \x/\y/\k in {0/1.9/1,2.2/1.9/2,0/0/3,2.2/0/4}{
\coordinate (n\k) at (\x,\y);}
\draw[edge] (n1)--(n2)--(n4)--(n3)--cycle (n1)--(n4) (n2)--(n3);
\ifnum\mode=1\draw[accent,line width=1.7pt] (n3)--(n4);\fi
\foreach \k in {1,...,4}{
\ifnum\mode=0
\node[circle,draw=ink,fill=ink!7,inner sep=1.2pt,minimum size=16pt] at (n\k) {\(\frac12\)};
\else
\ifnum\k<\numexpr\mode+2\relax\node[circle,fill=ink,inner sep=3.9pt] at (n\k) {};
\else\node[circle,draw=ink,fill=white,inner sep=3.75pt] at (n\k) {};\fi\fi}
\node[font=\sffamily\small,text=ink] at (1.1,-.66) {\legend};
\end{scope}}
\end{tikzpicture}
\figline{fig:cover}{Any two omitted vertices are adjacent. At least three vertices must be selected to cover all six edges.}
\end{center}

OpenAI~\cite[Sections~3--7]{openai} gives each graph vertex its own
pair of competing trees. Certain items stand for marks. An unmarked
path forces one tree to use a second supply of items. Which tree
uses that supply decides whether the graph vertex is selected.
The two endpoints of an edge share a further supply of items. If both
endpoints are left out, this supply is insufficient.

For the four vertices above and any fixed \(c\), the construction
has \(5B\) items of size greater than \(1/6\) for some integer \(B\).
Half of each choice at each vertex gives a fractional cost of \(B\).
No bin fits six items. A packing in \(B+c\) bins or fewer would give a
cover of size at most \(2+4/8<3\)~\cite[Theorem~3.1, Propositions~5.1
and~6.1, and Section~7]{openai}, which is impossible.

Doron-Arad~\cite[Theorem~1.3]{doron} obtained an
\(\Omega(\logs\mathrm{OPT})\) gap for item sizes arbitrarily close
to one third. Song~\cite{song} proved that, unless
\(\mathrm{P}=\mathrm{NP}\), no deterministic polynomial-time algorithm
can guarantee additive error \(o(\logs\mathrm{OPT})\).
Ripatti~\cite[Theorem~1]{ripatti} obtained a larger gap of order
\(\sqrt{\ln m/\ln\ln m}\) for \(m\) items. A fractional cover alone
does not give an MMS partition.
\ifprices Appendix~\ref{app:aps} uses Ripatti's bin covering result
for a different guarantee, the AnyPrice share.\fi

We use only one pair of trees. The final contradiction will concern
the number of available recipients. First we have to explain how a
single good, used in one triple, can do the work of a mark on many paths.
\clearpage

\running{Turning marks into goods}
\section{How can one good help two triples?}\label{sec:toy}

\subsection{Two goods at a vertex and a third good to make up the difference}

Call the goods associated with \(T_s\) \emph{side} \(s\), for \(s=1,2\).
The agents in either group can receive goods from either side.
At every vertex of \(T_s\) make two distinct goods. Put one, \(x\),
in a class \(X_s^*\) and the other, \(z\), in \(Z_s^*\). The star
distinguishes these tree goods from other goods we will add later.

Think of \(x\) as requiring an amount \(r(x)\) and \(z\) as supplying
at most \(b(z)\). We may pair goods from different vertices. If \(x\)
requires 3 and \(z\) can supply at most 2, the pair needs help. Make
a common pool \(D\) of third partners for both sides. A good \(g\in D\)
supplies \(\tau(g)\), which we call its \emph{reduction}. We want
each triple \((z,x,g)\) to satisfy
\begin{equation}\label{eq:need}
               r(x)-\tau(g)\le b(z).
\end{equation}
Thus a reduction of one suffices in the example. If \(x\) and \(z\)
already fit, we may use a good of reduction zero.

These amounts are \emph{scores}, which will enter the values of goods
as small adjustments. The scores of \(x,g\) are \(-r(x),\tau(g)\).
The score of \(z\) is bounded above by \(b(z)\). A triple of the
intended form is worth at least one if its scores sum to at least
zero. We prove this from the formula for values in
Section~\ref{sec:labels}. For now we work with the scores.

Why leave the score of \(z\) open? With a reduction of two, the
requirement of three leaves just one for \(z\) to supply. We can give
\(z\) score one and make the triple worth exactly one. The score
will be fixed once for each group when we construct its partition.

\subsection{Choosing the numbers}

Take one of the trees in Figure~\ref{fig:twotrees}. Give each vertex
an interval \([L,U)\), including \(L\) and excluding \(U\). Put
\(r(x)=U\). At an internal vertex put \(b(z)=U\) as well. At a leaf
put \(b(z)=L\). The example below places both leaf intervals inside
the parent interval.

\begin{center}
\begin{tikzpicture}[x=1cm,y=1cm,font=\small]
\draw[edge] (0,2.1)--(0,1.05)--(-.84,0) (0,1.05)--(.84,0);
\foreach \x/\y/\a in {0/2.1/o,0/1.05/a,-.84/0/v,.84/0/w}
\node[vertex,label=above left:{\(\a\)}] at (\x,\y) {};
\draw[quiet!45] (1.95,-.35)--(1.95,2.48);
\foreach \xl/\xr/\y/\lt/\rt/\name in {2.6/11.6/2.1/0/1000/o,3.05/11.15/1.05/1/10/a,3.95/4.85/0/2/3/v,8.45/9.35/0/7/8/w}{
\draw[ink,line width=1.1pt] (\xl,\y)--(\xr,\y);
\fill[ink] (\xl,\y) circle (2pt);
\draw[ink,fill=white] (\xr,\y) circle (2pt);
\node[below] at (\xl,\y){\(\lt\)};
\node[below] at (\xr,\y){\(\rt\)};
\node[above,text=ink] at ({.5*(\xl+\xr)},\y){\(\name\)};
}
\end{tikzpicture}
\figline{fig:intervals}{The root interval is \([0,1000)\). The lower two levels use a magnified scale. The filled endpoint is included and the open endpoint is excluded.}
\end{center}

\begin{center}
\begin{tabular}{@{}lcccc@{}}
\toprule
Vertex & \(o\) & \(a\) & \(v\) & \(w\)\\
\midrule
Requirement \(r(x)\)&1000&10&3&8\\
Bound \(b(z)\)&1000&10&2&7\\
\bottomrule
\end{tabular}
\end{center}
\clearpage

\subsection{The shortages at 2 and 7}

Could we fit all four pairs just by changing partners? The bound 2
has no candidate. The bounds 2 and 7 together have only the candidate
3. We call a number \(u\) at which we compare the two counts a
\emph{threshold}. A requirement becomes a candidate at \(u\) as
soon as it is at most \(u\). The shortage at 2 lasts until we reach
3. At 3 the requirement 3 starts to count. The two shortages therefore
occupy precisely \([2,3)\) and \([7,8)\).

For each positive depth make as many goods as the quota, each
supplying the length of an interval at that depth. Call them the
\emph{intermediate goods} \(D^*\). In the example we get one reduction
of 9 from depth one and one of 1 from depth two. We have a single
pool for both trees.

\textbf{Spend the reduction of 9 on the parent.}
The parent's requirement drops from 10 to 1. We can now meet
both shortages. To see the exchanges, sort the requirements before
and after this change. Match the new list to the sorted bounds.

\begin{center}
\begin{tikzpicture}[x=1cm,y=1cm,font=\small]
\foreach \y/\s in {2.45/Before,1.05/After,0/Bound}
\node[anchor=east,font=\small\sffamily,text=quiet] at (-.68,\y) {\s};
\foreach \x/\a/\b/\c in {0/3/1/2,2.6/8/3/7,5.2/10/8/10,7.8/1000/1000/1000}{
\draw[quiet!60] (\x,.76)--(\x,.29);
\node[text=ink] at (\x,2.45){\(\a\)};
\node[text=ink,font=\bfseries] at (\x,1.05){\b};
\node at (\x,0){\(\c\)};}
\draw[-stealth,quiet] (.13,2.18)--(2.4,1.3);
\draw[-stealth,quiet] (2.75,2.18)--(5.01,1.3);
\draw[-stealth,quiet] (7.8,2.18)--(7.8,1.32);
\draw[-stealth,accent,line width=1.1pt] (4.96,2.2) to[out=190,in=22] (.2,1.25);
\node[fill=white,text=accent,inner sep=2pt] at (1.83,1.65) {\(-9\)};
\end{tikzpicture}
\figline{fig:shift}{The new first entry frees 3 for the bound 7 and 8 for the bound 10. Read the bottom two rows vertically.}
\end{center}

With vertex subscripts, the actual pairs are as follows. A zero
in the third column uses a fresh good of reduction zero.
\begin{center}
\renewcommand{\arraystretch}{1.17}
\begin{tabular}{@{}cccc@{}}
\toprule
Bound good & Requirement good & Reduction & Comparison\\
\midrule
\(z_v\)&\(x_a\)&9&\(10-9=1\le 2\)\\
\(z_w\)&\(x_v\)&0&\(3\le 7\)\\
\(z_a\)&\(x_w\)&0&\(8\le 10\)\\
\(z_o\)&\(x_o\)&0&\(1000\le1000\)\\
\bottomrule
\end{tabular}
\end{center}

The reduction of 9 occurs only once. It changes the count at every
threshold in \([1,10)\). More generally, the pair \((x,g)\)
adds one candidate at \(u\) precisely when
\begin{equation}\label{eq:cross}
                    r(x)-\tau(g)\le u<r(x).
\end{equation}
We say the pair \emph{crosses} \(u\). A reduction of one can cross
2 or 7, depending on the requirement we choose. Its interval has
length one, so no choice lets it cross both.

\clearpage
\subsection{Why do the dividers need a best good?}

Each side would like the reduction of 9. Whichever side misses it
cannot meet all four bounds, even with the reduction of 1. This
already creates a conflict, but it creates a problem for the divider
as well. A divider from group 1 must handle the goods on \emph{both}
sides, as must a divider from group 2.

Add one good supplying the full root requirement \(F=1000\). Lowering
the root entry to zero adds a candidate at every threshold in
\([0,F)\). Call the goods supplying \(F\) the \emph{best goods in \(D\)}
and denote their set by \(D^1\). Write \(D^0\) for the zero reductions.
The superscripts 1 and 0 refer to fractions of \(F\).
We now have eight positions for \(D\), filled by the best good, the
two intermediate goods and five goods in \(D^0\).

For group 1 use \(10-9=1\) and \(3-1=2\) on side 1 and
\(1000-1000=0\) on side 2. Here are the sorted lists.
\begin{center}
\renewcommand{\arraystretch}{1.17}
\begin{tabular}{@{}lrrrr@{}}
\toprule
Bounds on either side&2&7&10&1000\\
\midrule
Side 1 after the intermediate reductions&1&2&8&1000\\
Side 2 after the root reduction&0&3&8&10\\
\bottomrule
\end{tabular}
\end{center}
For this example set each \(z\)'s group 1 score to the entry under
its bound on its side. For group 2 exchange the last two rows.
This gives both dividers a partition. Could four agents of each
group share the first partition?

Consider the column with bound 2. On side 2 the \(z\) in that
column has score 0 for group 1 and 1 for group 2. Since the other
two goods have the same scores for both groups, group 2 can take
that triple. Give the side 1 triple to group 1. Repeat in each
column, giving group 2 a triple on whichever side its score is at
least as high. Exchanging the rows ensures that such a side exists.

The shortage determines where the best good goes, but leaves us
enough freedom to choose the recipients.

\subsection{Why make several pairs of goods at each vertex?}

At the leaf \([2,3)\), make two goods requiring 3 and two with bound
2. Moving just one requirement down to 2 leaves one bound short.
A second crossing, say \(10-9=1\) at the parent, fills the gap.
This illustrates two marks on the path to this leaf. To do it on
every path separately in each tree while retaining the shared
conflict, use Lemma~\ref{lem:trees} with \(d=2\).

In general make \(d\) distinct \(x\)'s and \(d\) distinct \(z\)'s at
every vertex. Each leaf creates a shortage of \(d\). A mark lowers
just \emph{one} requirement. We still supply only \(p_k\) intermediate
goods at depth \(k\), and we supply \(d\) best goods in total.

Section~\ref{sec:lists} will prove that, however the intermediate
goods are used, one side has a threshold at which they add no
candidate. With \(d=10\), that side might have 20 candidates for 30
bounds. Even nine best goods could raise the count only to 29.
All ten must go to that side. Our next task is to make this choice
matter to the people receiving the triples.
\clearpage

\running{Which agents can use the remaining goods?}
\section{From one missing good to thirty recipients}\label{sec:index}

\subsection{Two possible partners for a new bound}

Return to the two small trees. Suppose side 2 gets the best good.
We will add five triples' worth of goods and try to force three of
the five into group 1. We first explain the rules we want the values
to enforce. Section~\ref{sec:labels} derives the rules from additive
valuations.

On side 1 add a good \(z\) with bound 200 to \(Z_1^*\), and two
goods \(x^+,x^-\) to \(X_1^*\). Call the enlarged classes \(Z_1,X_1\).
We want every \(Z_1\) good to take one partner from \(X_1\) and one
from \(D\). We write \((Z_1,X_1,D)\) for a triple of this form.

\begin{center}
\renewcommand{\arraystretch}{1.2}
\begin{tabular}{@{}lccc@{}}
\toprule
Recipient & Bound on \(z\)& \(x^+\) requires & \(x^-\) requires\\
\midrule
Group 1 &200&\(\mathbf{200}\)&210\\
Group 2 &200&210&250\\
\bottomrule
\end{tabular}
\end{center}
For the moment suppose \(z\) must take one of the two new partners.
Without the best good, even the largest reduction gives it only
\(200+9=209\). Exactly one entry fits. The triple must take \(x^+\)
and go to group 1. A difference of ten in the requirements is enough
to force this choice.

\subsection{The partner left over}

Introduce a good \(y\) in a new class \(Y_1\). It takes one partner
from \(X_1\) and one from a new class \(P_1\) containing an ordinary
good \(P_1^0\) and a preferred good \(P_1^+\). The table shows the
scores if \(y\) gets \(x^-\). Recall that the score of \(x^-\) is the
negative of its requirement.

\begin{center}
\renewcommand{\arraystretch}{1.15}
\begin{tabular}{@{}lrrrr@{\quad}rr@{}}
\toprule
 & \(y\)& \(x^-\)&\(P_1^0\)&\(P_1^+\)& Sum with \(P_1^0\)& Sum with \(P_1^+\)\\
\midrule
Group 1&200&\(-210\)&0&10&\(-10\)&\(\mathbf{0}\)\\
Group 2&210&\(-250\)&0&30&\(-40\)&\(-10\)\\
\bottomrule
\end{tabular}
\end{center}
Again only group 1 can accept the triple, and it needs the preferred
good. This explains the entry 250. Group 2 values the preferred good
more, but its contribution of 30 still leaves a deficit of ten.
If \(y\) could use \(x^+\), group 2 could take it with an ordinary
good since \(210-210+0=0\).

Repeat this construction on side 2, interchanging the groups. We
now have four new triples, two per side. Forcing two of the four
into a group that contains half the agents will not suffice.
We need a fifth triple whose recipient depends on which side
went without the best good.

\clearpage
\subsection{A fifth triple that either side can force}

One good in each of \(P_1,P_2\) remains. Add a good of score \(-30\)
for both groups, in a new class \(W\). It must take one partner from
each of \(P_1,P_2\). The entries below are the score sums of its triple.

\begin{center}
\renewcommand{\arraystretch}{1.15}
\begin{tabular}{@{}llrrl@{}}
\toprule
From \(P_1\)&From \(P_2\)&Group 1&Group 2&Who accepts?\\
\midrule
Ordinary&Ordinary&\(-30\)&\(-30\)&Neither\\
Ordinary&Preferred&0&\(-20\)&Only group 1\\
Preferred&Ordinary&\(-20\)&0&Only group 2\\
Preferred&Preferred&10&10&Both\\
\bottomrule
\end{tabular}
\end{center}

If \(Y_1\) took the preferred \(P_1\), only the second row can work.
Group 1 must take the \(W\) triple as well. If \(Y_2\) took the
preferred \(P_2\), the third row forces group 2. In either case we
can hope to count three recipients from one group.

\textbf{Why repeat the five triples?}
The trees themselves need eight triples. If we make \(R\) collections
of the new goods, including two zero reductions apiece, we have
\(5R+8\) triples. For \(R=10\) the count we want is
\[
                 3R=30>29=(5R+8)/2 .
\]
Keep just one pair of trees. All ten collections must use the same
pool \(D\), with one best good.

\subsection{Why the ten collections must have different values}

Let \(\Pi_i\) be the intended partition for group \(i\). In \(\Pi_2\)
the divider would like all ten \(Y_1\)'s to use plus goods and ordinary
\(P_1\)'s. That leaves ten minus goods for the \(Z_1\)'s. If the
collections are identical, ten requirements of 250 face ten bounds
of 200. At threshold 200 the three small tree entries on each list
cancel. The shortage is ten, and lowering the root to zero helps
only once at this threshold.

Give collection \(j\) its own starting bound \(b_j=200+70(j-1)\),
\(1\le j\le10\). The subscript \(j\) is its \emph{index}. Add the
same increment to the requirements and the \(Y\) scores. The gaps
within a collection are unchanged.

\begin{center}\small
\renewcommand{\arraystretch}{1.25}
\begin{tabular}{@{}lcccc@{}}
\toprule
& Bound on \(Z_{1,j}\)&\(X^+_{1,j}\) requires&\(X^-_{1,j}\) requires&\(Y_{1,j}\) supplies\\
\midrule
Group 1 & \(b_j\)&\(b_j\)&\(b_j+10\)&\(b_j\)\\
Group 2 & \(b_j\)&\(b_j+10\)&\(b_j+50\)&\(b_j+10\)\\
\bottomrule
\end{tabular}
\end{center}

Now the first minus good requires 250, too much for 200 but small
enough for 270. The second needs 320 and fits under 340. The last
needs 880 and fits under 1000. Lowering the root requirement to zero
leaves the tree entry 10 free for 200. One reduction has helped at
ten \emph{different} thresholds. Nothing requires agents to match indices.

\clearpage
\subsection{What if the agents exchange partners?}\label{sec:prefixexample}

In \(\Pi_2\) these exchanges let group 2 handle all of side 1. The
two dividers plan to use the scarce goods as follows. Each entry
names the class taking the indicated goods.

\begin{center}
\renewcommand{\arraystretch}{1.15}
\begin{tabular}{@{}lccc@{}}
\toprule
Partition & Best good in \(D\)& Preferred \(P_1\)&Preferred \(P_2\)\\
\midrule
\(\Pi_1\) for group 1&\(Z_2\)&\(Y_1\)&\(W\)\\
\(\Pi_2\) for group 2&\(Z_1\)&\(W\)&\(Y_2\)\\
\bottomrule
\end{tabular}
\end{center}

In an allocation the agents can also exchange partners. Suppose
side 1 has no best good. Perhaps the \(Z_1\) with bound 270 takes
a plus good from index 1. We need to identify a triple that takes
the plus good at index 2. We do not need to identify its \(Z_1\)
good in advance.

Call the two \(X_1\) goods at index 2 \emph{current}. Five \(X_1\)
goods are earlier, namely the three small tree requirements \(3,8,10\)
and the two goods at index 1. All others are later, including the
root requirement of 1000.

\begin{center}
\begin{tikzpicture}[font=\small,x=1cm,y=1cm]
\node[font=\footnotesize\sffamily,text=quiet] at (2.4,1.67) {Five earlier partners};
\node[font=\footnotesize\sffamily,text=ink] at (5.97,1.67) {Current};
\foreach \y in {0,.82}{
\foreach \k in {1,...,5}{
\draw[quiet!60,fill=quiet!5] ({.97*(\k-1)},\y) rectangle ++(.87,.54);
\node at ({.97*(\k-1)+.435},\y+.27) {\k};}
\draw[ink,fill=ink!10] (4.98,\y) rectangle ++(.94,.54);
\node[text=ink] at (5.45,\y+.27){\(X_{1,2}^+\)};}
\draw[ink,fill=ink!10] (6.05,0) rectangle ++(.94,.54);
\node[text=ink] at (6.52,.27){\(X_{1,2}^-\)};
\node[anchor=east] at (-.28,1.09){Five \(Z_1\)'s and the first \(Y_1\)};
\node[anchor=east] at (-.28,.27){Include the second \(Y_1\)};
\end{tikzpicture}
\figline{fig:prefix}{Each box is a distinct partner. The second row counts the first six triples again, together with a seventh.}
\end{center}

\textbf{Six triples.}
Take the five \(Z_1\) goods with bounds \(2,7,10,200,270\), and the
first \(Y_1\). The \(Z_1\)'s with their reductions can supply at most
\(270+9=279\), and the first \(Y_1\) with a \(P_1\) can supply at most
\(210+30=240\). The current minus requires at least 280 and a later
partner at least 340. With only five earlier partners, someone must
take the current plus. It needs at least 270, so it goes with a
\(Z_1\). Group 2 would need 280, so group 1 receives the triple.

\textbf{Seven triples.}
Include \(Y_{1,2}\). Its maximum contribution with a \(P_1\) is
\(280+30=310\), still below 340. Both current partners must be used.
None of the first six can take the minus, so \(Y_{1,2}\) must. It
needs a preferred \(P_1\) and a group 1 recipient.

Why does this work at every index? At index \(j\), even the best
\(P_1\) and a current \(Y_1\) supply at most \(b_j+40\). A later
partner requires at least \(b_j+70\). An earlier \(Y_1\) and a
preferred \(P_1\) supply at most \(b_j-30\), too little even for
the current plus.

At index \(j\) the same two counts exceed the \(3+2(j-1)\) earlier
partners by one and two. The current goods identify different triples
at different indices. We obtain ten \(Z_1\) and ten \(Y_1\) triples
for group 1. The latter use every preferred \(P_1\), forcing all ten
\(W\) triples into group 1 as well. There are only 29 agents in it.
The proof below justifies the assumed triple forms and repeats the
count when copies can spoil some of the comparisons.
\clearpage

\running{Thresholds and tree goods}
\section{The numerical construction}\label{sec:lists}

A missing good can affect all ten counts in the example. To tolerate
copies, we want each index to force many triples, even after a few
exceptions. We use \(d\) goods in place of each indexed good and
use Lemma~\ref{lem:trees} with that same \(d\).

\subsection{Matching with ties}

Suppose we have two lists of the same length. We can match every
requirement to a distinct bound at least as large exactly when
\begin{equation}\label{eq:sorted}
  \#\{\text{requirements}\le u\}\ \ge\
  \#\{\text{bounds}\le u\}\qquad\text{for every real }u .
\end{equation}
Every bound counted on the right needs a different entry counted
on the left. Conversely, take \(u\) to be the \(k\)th smallest bound.
At least \(k\) requirements are at most \(u\), so the \(k\)th smallest
requirement fits. We may therefore match the two sorted lists in
order, breaking ties arbitrarily. This is the sorted comparison
of OpenAI~\cite[following equation~(4.2)]{openai}.

\subsection{How large can the remaining shortage be?}

Fix \(d\ge1\) and the two trees. With \(|T_s|\) counting vertices,
including the root, put
\[
 t_s^*=d|T_s|,\qquad p=\sum_{k=1}^{h_*}p_k .
\]
Start with \(t_s^*\) goods in each of \(X_s^*,Z_s^*\) and \(p\) goods in
\(D^*\). Before we choose the partners in \(D^*\), write
\[
 \Delta_s(u)=|\{z\in Z_s^*:b(z)\le u\}|
              -|\{x\in X_s^*:r(x)\le u\}|.
\]
Pairing \(x\) with \(g\) replaces \(r(x)\) by \(r(x)-\tau(g)\).
The deficit falls by one at every threshold the pair crosses,
as defined in~\eqref{eq:cross}. In a set of disjoint pairs each good
occurs at most once.

\begin{lemma}\label{lem:lists}
Fix an integer \(F>10\). There are rational requirements \(r(x)\)
and bounds \(b(z)\) in \((0,10]\cup\{F\}\), exactly \(d\) entries
of each list equal to \(F\), and rational reductions
\(\tau(g)\in(0,10)\) on \(D^*\), such that
\begin{enumerate}\setlength{\itemsep}{3pt}
\item On either side, \(\Delta_s(u)\in\{0,d\}\), and \(\Delta_s(u)=0\)
outside \((0,10)\).
\item For each side \(s\) separately, there is a set of disjoint pairs
in \(X_s^*\times D^*\) giving at least \(\Delta_s(u)\) crossings
at every \(u\).
\item For every set of disjoint pairs in
\((X_1^*\cup X_2^*)\times D^*\), there are \(s,u\) with
\(\Delta_s(u)=d\) and no crossing at \(u\) by a pair from \(X_s^*\).
\end{enumerate}
\end{lemma}

The two pairings in part 2 may use the same intermediate good.
In part 3 each such good can occur at most once across both sides.
There is no requirement to pair every good or to respect the depth
of a vertex when choosing partners.
\clearpage

\begin{proof}[Proof of Lemma~\ref{lem:lists}]
We use the interval and crossing arguments of
OpenAI~\cite[equations~(3.5), (3.13) and Lemmas~3.2, 6.2--6.3]{openai}.

\topic{Placing the intervals.}
Let \(A\) be the largest number of children of any vertex in either
tree. Give each root the interval \([0,F)\). For depth \(k\ge1\)
let
\[
                  \lambda_k=\frac{10}{(2A+2)^k}.
\]
If a parent's interval starts at \(L\), the \(j\)th child at depth
\(k\), numbered from one, receives
\[
        [L+2j\lambda_k,\ L+(2j+1)\lambda_k).
\]
The furthest right endpoint is at most \((2A+1)\lambda_k\) from \(L\).
This is strictly less than 10 at the first depth and strictly less
than \(\lambda_{k-1}\) thereafter. Thus children lie inside their
parent and all nonroot endpoints are in \((0,10)\).
Within a tree there is a gap of at least \(\lambda_k\) between
any two depth-\(k\) intervals. This follows from the formula for
siblings and from the gap between parents otherwise.

\topic{Making the goods.}
At a vertex with interval \([L,U)\) make \(d\) requirements equal
to \(U\). Make \(d\) bounds equal to \(L\) at a leaf, or to \(U\)
at a vertex with children. Only the root gives entries equal to
\(F\). For every \(k\ge1\) make \(p_k\) goods of reduction
\(\lambda_k\) in the common pool. Internal vertices cancel in
\(\Delta_s\). Each leaf contributes \(d\) precisely on its interval.
Distinct leaf intervals on a side are disjoint, proving part 1.

\topic{From marks to pairs.}
On one tree take the marking of Lemma~\ref{lem:trees}. At a marked
vertex of depth \(k\) pair one requirement \(U\) with a fresh good
of reduction \(\lambda_k\). The quotas ensure we have enough.
Since \(U-\lambda_k=L\), the pair crosses the entire interval.
Every leaf interval lies in at least \(d\) marked intervals on its
path. This gives part 2.

\topic{From arbitrary pairs back to marks.}
Consider a pair on side \(s\) using a reduction \(\lambda_k\).
Its crossed thresholds are \([r(x)-\lambda_k,r(x))\). If any left
endpoints of leaf intervals lie there, they all belong to one
depth-\(k\) interval of \(T_s\), by the gap bound. Mark its vertex.
The reduction determines the depth of the mark, even when \(x\)
came from a different depth.

\begin{center}
\begin{tikzpicture}[x=1cm,y=1cm,font=\small]
\draw[active] (0,1.1)--(3.7,1.1) (7.9,1.1)--(11.6,1.1);
\node[above] at (1.85,1.1){\(v\)};
\node[above] at (9.75,1.1){\(w\)};
\draw[quiet,stealth-stealth] (3.75,1.1)--(7.85,1.1) node[midway,fill=white]{gap \(\ge\lambda_k\)};
\foreach \a in {.7,2.3,8.42,10.49}{
\draw[edge] (\a,.58)--++(.54,0);
\fill[ink] (\a,.58) circle (1.85pt);}
\draw[accent,line width=1.1pt] (8.42,.58) circle (4.3pt);
\draw[densely dotted,accent] (5.26,-.05)--(5.26,.69) (8.96,-.05)--(8.96,.69);
\draw[accent,stealth-,line width=1pt] (5.26,0)--(8.96,0) node[midway,below]{reduction \(\lambda_k\)};
\end{tikzpicture}
\figline{fig:gap}{A reduction used on a leaf crosses the circled endpoint. Mark \(w\) at depth \(k\). No leaf under \(v\) can be reached by the same reduction.}
\end{center}

Merge repeated marks. Each intermediate good accounts for at most
one mark, so both trees together obey the quotas. By
Lemma~\ref{lem:trees} some leaf has an unmarked path. At its left
endpoint the deficit is \(d\). Any crossing from that side there
would have marked the path, proving part 3.
\end{proof}
\clearpage

\running{Goods and valuations}
\section{The goods and the two valuations}\label{sec:goods}

\subsection{How many goods do we need?}

Choose \(d\) and its trees, fixing \(t_1^*,t_2^*,p\). Choose
integers \(R\ge1\) and \(e\ge0\) with \(Rd\ge p\). We use \(R\)
indices. The \(e\) extra pairs of tree entries let us obtain every
sufficiently large \(n\). Set
\begin{equation}\label{eq:population}
 J=Rd,\qquad t_1=t_1^*+e,\qquad t_2=t_2^*,\qquad
 t=t_1+t_2,\qquad n=5J+t .
\end{equation}
Group \(N_1\) has \(\lfloor n/2\rfloor\) agents and group \(N_2\)
has \(\lceil n/2\rceil\). Write \(v_i\) for the common valuation of
the agents in \(N_i\). We use \(i\) for the recipient's group, \(s\)
for a side of the construction and \(j\) for an index. Write
\(\opp=3-s\) and \(\oth=3-i\).

For \(1\le j\le R\) put
\[
                b_j=200+70(j-1),\qquad F=b_R+170.
\]
Apply Lemma~\ref{lem:lists} with this \(F\). Enlarge \(X_1^*\) by
\(e\) requirements equal to \(F\) and \(Z_1^*\) by \(e\) bounds
equal to \(F\). They cancel in the deficit. The pairings in part 2
still work. For part 3, first ignore pairs involving new entries.
The missed threshold is below 10. An intermediate reduction leaves
every new requirement above \(F-10>10\), so none crosses it.

There are five classes of high goods and five of low goods.
Each group will value every high good above every low good.
\[
 \begin{aligned}
 H&=Z_1\sqcup Z_2\sqcup Y_1\sqcup Y_2\sqcup W,\\
 L&=X_1\sqcup X_2\sqcup P_1\sqcup P_2\sqcup D,\qquad M=H\sqcup L .
 \end{aligned}
\]
We name the intended triples by their high goods. Each of the first
two rows applies on both sides.
\begin{center}\rowstyle
\begin{tabular}{@{}lcl@{\qquad}lc@{}}
\toprule
High class&Size&Low partners&Low class&Size\\
\cmidrule(r){1-3}\cmidrule(l){4-5}
\(Z_s\)&\(J+t_s\)&\(X_s,D\)&\(X_s\)&\(2J+t_s\)\\
\(Y_s\)&\(J\)&\(X_s,P_s\)&\(P_s\)&\(2J\)\\
\(W\)&\(J\)&\(P_1,P_2\)&\(D\)&\(2J+t\)\\
\bottomrule
\end{tabular}
\end{center}
Thus \(|H|=n\), \(|L|=2n\) and \(|M|=3n\). The \(Z_s\) and \(Y_s\)
triples together use exactly \(2J+t_s\) goods in \(X_s\). The \(Y_s\)
triples leave half of \(P_s\) for \(W\). The \(Z_1,Z_2\) triples
account for all \(2J+t\) positions in \(D\).

For every \(s,j\) make \(d\) distinct goods in each of
\(Z_{s,j},Y_{s,j},X_{s,j}^+,X_{s,j}^-\). Thus
\[
\begin{aligned}
 Z_s&=Z_s^*\sqcup\bigsqcup_{j=1}^R Z_{s,j},&
 Y_s&=\bigsqcup_{j=1}^R Y_{s,j},\\
 X_s&=X_s^*\sqcup\bigsqcup_{j=1}^R(X_{s,j}^+\sqcup X_{s,j}^-).
\end{aligned}
\]
Split \(P_s\) into \(J\) preferred goods \(P_s^+\) and \(J\) ordinary
goods \(P_s^0\). The pool \(D\) has \(p\) intermediate goods \(D^*\),
\(d\) best goods \(D^1\) and \(2J+t-p-d\) zero reductions \(D^0\).
The last count is nonnegative since \(J\ge p\) and \(t\ge2d\).
\clearpage

\subsection{How can values enforce the five forms?}\label{sec:labels}

An agent can receive any subset of \(M\). So far the five forms
are just a plan for the partitions. We use integer labels to make
them necessary in an allocation without copies. With copies we will
be able to retain most triples in these forms.

Give every good \(g\) the label \(\ell(g)\) of its class. The two
groups use the same labels.
\begin{center}\rowstyle
\begin{tabular}{@{}lccccc@{\quad}ccccc@{}}
\toprule
&\multicolumn{5}{c}{Low goods}&\multicolumn{5}{c}{High goods}\\
\cmidrule(r){2-6}\cmidrule(l){7-11}
Class & \(D\)& \(P_2\)& \(P_1\)& \(X_1\)& \(X_2\)& \(Y_2\)& \(Z_2\)& \(Y_1\)& \(Z_1\)& \(W\)\\
Label &0&1&2&5&8&10&11&12&14&16\\
\bottomrule
\end{tabular}
\end{center}
For example, the partners of \(Z_1\) have labels 5 and 0. Giving
\(Z_1\) label \(19-5-0=14\) makes its triples sum to 19.

Let \(\sigma_i(g)\in[-F,F]\) be the rational score for group \(i\).
For the given \(\varepsilon>0\) choose a rational
\(0<\eta<\min\{1/66,\varepsilon/11\}\). Set
\begin{equation}\label{eq:value}
       v_i(g)=\frac13+\eta\left(\ell(g)-\frac{19}3+
                                      \frac{\sigma_i(g)}{4F}\right).
\end{equation}
Doron-Arad~\cite[equation~(2.5) and Claims~2.1--2.2]{doron} uses
an integer and a smaller adjustment to determine which triples fit
in a bin. Here the adjustment depends on the recipient.

The expression in parentheses is between \(-19/3-1/4\) and
\(16-19/3+1/4\). Its absolute value is less than ten. Hence each value
is positive, below \(1/2\) and within \(\varepsilon\) of \(1/3\).
The score terms of two goods differ by at most \(1/2\) after scaling,
so a higher label always gives a higher value. A good in \(D^0\)
has label and score zero, yet is worth \(1/3-19\eta/3>0\).

Call a bundle \emph{acceptable} to group \(i\) if its value is at
least one. Write \(\ell(B)\) and \(\sigma_i(B)\) for the sums over
a bundle \(B\). For a triple,
\[
  v_i(B)=1+\eta\left(\ell(B)-19+\frac{\sigma_i(B)}{4F}\right).
\]
The last term inside the parentheses has absolute value at most
\(3/4\), so every acceptable triple has label sum at least 19.
At equality we have the promised test
\begin{equation}\label{eq:test}
 \ell(B)=19\quad\Longrightarrow\quad
 \bigl(v_i(B)\ge1\ \Longleftrightarrow\ \sigma_i(B)\ge0\bigr).
\end{equation}

Two high goods already give a sum of at least 20. Three low goods
with at most one 8 give at most \(8+5+5=18\), and two 8s would need a
3. For the high labels \(10,11,12,14,16\), respectively, the only low
pairs completing 19 are \((1,8),(0,8),(2,5),(0,5),(1,2)\). Thus the
triples of sum 19 are exactly
\[
        (Z_s,X_s,D),\qquad(Y_s,X_s,P_s)\quad(s=1,2),
        \qquad(W,P_1,P_2).
\]
The class sizes alone allow a partition of these forms, so
\(\ell(M)=19n\). Without copies every recipient needs three goods
or more. With \(3n\) goods, everyone must get three. The average
label sum is then 19, forcing every sum to equal 19.

\clearpage
\subsection{Which recipients can accept each triple?}\label{sec:scores}

For goods on side \(s\), read the first score column for group
\(s\) and the second for group \(\opp\). On side 2, for instance,
a plus good has score \(-b_j\) for group 2.
\begin{center}
\renewcommand{\arraystretch}{1.32}
\begin{tabular}{@{}lcc@{\qquad}lcc@{}}
\toprule
Good & \(\sigma_s\) & \(\sigma_{\opp}\)&Good&\(\sigma_s\)&\(\sigma_{\opp}\)\\
\midrule
\(X_{s,j}^+\)&\(-b_j\)&\(-b_j-10\)&\(P_s^+\)&10&30\\
\(X_{s,j}^-\)&\(-b_j-10\)&\(-b_j-50\)&\(P_s^0\)&0&0\\
\(Y_{s,j}\)&\(b_j\)&\(b_j+10\)&\(W\)&\(-30\)&\(-30\)\\
\bottomrule
\end{tabular}
\end{center}
On tree goods use the requirements and bounds already chosen.
On indexed \(Z_{s,j}\) goods set \(b(z)=b_j\). All goods in \(D\)
have a common score \(\tau(g)\) for both groups. This leaves the
following entries.
\begin{center}
\renewcommand{\arraystretch}{1.23}
\begin{tabular}{@{}lcc@{}}
\toprule
Class & Number & Score for group \(i\)\\
\midrule
\(X_s^*\)&\(t_s\)&\(-r(x)\)\\
\(Z_s^*\)&\(t_s\)&\(\sigma_i(z)\le b(z)\)\\
\(Z_{s,j}\)&\(d\) per index&\(\sigma_i(z)\le b_j\)\\
\midrule
\(D^0\)&\(2J+t-p-d\)&0\\
\(D^*\)&\(p\)&\(\tau(g)\in(0,10)\)\\
\(D^1\)&\(d\)&\(F\)\\
\bottomrule
\end{tabular}
\end{center}
Every specified score belongs to \([-F,F]\), since \(b_R+50<F\).
Only the exact scores of the \(Z_s\) goods remain to be chosen.

Write \(r_i(x)=-\sigma_i(x)\) for \(x\in X_s\). On \(X_s^*\) this
is \(r(x)\) for either group. For \(z\in Z_s\), \(x\in X_s\), \(g\in D\),
the test~\eqref{eq:test} gives
\begin{equation}\label{eq:bound}
 v_i(\{z,x,g\})\ge1\quad\Longleftrightarrow\quad
 r_i(x)-\tau(g)\le\sigma_i(z),\qquad\text{where }\sigma_i(z)\le b(z).
\end{equation}
A bound can therefore rule out a triple before we know the exact
score. We record three implications for acceptable triples.

\begin{enumerate}\setlength{\itemsep}{7pt}
\item \textbf{\(Z_s\) with a current partner.}
Suppose \(b(z)\le b_j\) and \(g\notin D^1\). Together they supply
strictly less than \(b_j+10\). Of the two kinds of \(X_s\) goods
at \(j\), only \(X_{s,j}^+\) can work and only for group \(s\).
All other choices require at least \(b_j+10\).

\item \textbf{\(Y_{s,j}\) with \(X_{s,j}^-\).}
The two scores add to \(-10\) for group \(s\) and \(-40\) for group
\(\opp\). A preferred \(P_s^+\) changes these to 0 and \(-10\).
The triple must use \(P_s^+\) and go to \(N_s\).

\item \textbf{\(W\) going to \(N_{\opp}\).}
A good from \(P_{\opp}\) supplies at most ten to group \(\opp\).
A preferred \(P_s^+\) is indispensable to cover the 30 required.
For example, \((W,P_1^0,P_2^+)\) has sums \(0,-20\), so its two
values are \(1\) and \(1-5\eta/F\).
\end{enumerate}
\clearpage

\running{The two MMS partitions}
\section{How each group can divide all the goods}\label{sec:parts}

Fix \(i\in\{1,2\}\). A divider in group \(i\) uses \(v_i\) for every
triple in \(\Pi_i\), including those made from the goods on the other
side. Side \(i\) will use all intermediate goods. Side \(\oth\)
will use every best good.

\subsection{Assigning the partners}

At each index \(j\) make \(d\) triples of each of the first two kinds
in the table. Make \(J\) of the last kind altogether. Always take
distinct goods.
\begin{center}\rowstyle
\begin{tabular}{@{}lccl@{}}
\toprule
High good&Partner&Partner&Score sum for \(i\)\\
\midrule
\(Y_{i,j}\)&\(X_{i,j}^-\)&\(P_i^+\)&\(b_j-(b_j+10)+10=0\)\\
\(Y_{\oth,j}\)&\(X_{\oth,j}^+\)&\(P_{\oth}^0\)&\((b_j+10)-(b_j+10)+0=0\)\\
\(W\)&\(P_i^0\)&\(P_{\oth}^+\)&\(-30+0+30=0\)\\
\bottomrule
\end{tabular}
\end{center}
All goods in \(P_1,P_2\) are used. For \(Z_i\) we have \(J\) indexed
plus goods and \(t_i\) tree goods in \(X_i\). For \(Z_{\oth}\) we
have \(J\) indexed minus goods and \(t_{\oth}\) tree goods in
\(X_{\oth}\). There are \(2J+t\) remaining \(X\) goods and equally
many goods in \(D\).

On side \(i\) use part 2 of Lemma~\ref{lem:lists} for the tree entries.
Pair any unused intermediate goods with distinct indexed plus goods
on that side, possible since \(J\ge p\). On side \(\oth\) pair the
\(d\) best goods with the \(d\) root entries of requirement \(F\).
Use a distinct zero reduction for each remaining \(X\) good.

\subsection{Why the bounds suffice}

On side \(i\), every indexed plus requirement equals its bound
\(b_j\) before any reductions. The only deficit is \(\Delta_i\).
The intermediate goods on the tree cover that deficit at every
threshold. Reducing any indexed requirement can only help.

On side \(\oth\), the indexed minus requirements are \(b_j+50\).
Before using the best goods, the total deficit at \(u\) is
\begin{equation}\label{eq:profile}
   \Delta_{\oth}(u)+d\,\bigl|\{j:b_j\le u<b_j+50\}\bigr| .
\end{equation}
The indexed intervals start 70 apart and have length 50. None
meets \((0,10)\), and all end below \(F\). Hence the deficit is
at most \(d\) everywhere and zero outside \([0,F)\).
Lowering \(d\) root entries from \(F\) to zero supplies exactly
\(d\) more candidates throughout this range.
\begin{center}
\begin{tikzpicture}[x=1cm,y=1cm,font=\footnotesize]
\draw[quiet,-stealth] (0,0)--(13.45,0) node[right]{\(u\)};
\draw[quiet,-stealth] (0,0)--(0,1.22);
\node[left] at (0,.85){\(d\)};
\foreach \a/\b in {.36/.7,.99/1.42,2.54/3.98,4.55/5.99,6.56/8,10.22/11.66}{
\fill[ink!12] (\a,0) rectangle (\b,.85);
\draw[active] (\a,0)--(\a,.85)--(\b,.85)--(\b,0);}
\foreach \x/\lab in {0/0,2.54/200,3.98/250,4.55/270,5.99/320,6.56/340,8/390,12.95/F}
\node[below] at (\x,0){\(\lab\)};
\node at (9.15,.42){\(\cdots\)};
\node[above] at (1,.85){tree};
\node[above] at (11,.85){last index};
\draw[accent,-stealth,line width=1.1pt] (12.95,-.58)--(0,-.58);
\end{tikzpicture}
\figline{fig:profile}{The deficit in~\eqref{eq:profile}, shown schematically. The root reductions cover the entire range indicated by the arrow.}
\end{center}
\clearpage

\subsection{Fixing the remaining scores}

On each side match the sorted list of reduced requirements with
the sorted list of bounds. Inequality~\eqref{eq:sorted} holds by
the preceding calculation. All entries on a side participate in
the same sort. If \(z\) receives \((x,g)\), put
\begin{equation}\label{eq:exact}
                   \sigma_i(z)=r_i(x)-\tau(g).
\end{equation}
This rational number is at most \(b(z)\) and lies in \([-F,F]\)
since \(0<r_i(x)\le F\) and \(0\le\tau(g)\le F\). It makes the
three scores sum to zero.

Do this separately for \(i=1,2\). The second run fills in the
second score of each \(z\) without changing the first. Every original
good occurs exactly once in each partition. Each triple in \(\Pi_i\)
has label sum 19 and score sum zero for group \(i\). Consequently
\(v_i(M)=n\) and every triple is worth one. The average rules out a
larger minimum. This proves \(\mu_a=1\) for all agents.

\subsection{The complete scores for 58 agents}\label{sec:58}

Take \(d=1,R=10,e=0\) and the two four-vertex trees of
Figure~\ref{fig:twotrees}. Use Figure~\ref{fig:intervals} for the
intervals. The same proof of Lemma~\ref{lem:lists} works since the
leaf gap is \(4>1\) and there is only one depth-one interval per
tree. Thus \(t_1=t_2=4,\ p=2,\ F=1000\). Each side has 14 goods in
\(Z_s\), 10 in \(Y_s\), 24 in \(X_s\) and 20 in \(P_s\). The ten \(W\)'s
and 28 goods in \(D\) bring the total to 174.

For \(\Pi_1\) use the reductions \(10-9=1\), \(3-1=2\) on side 1 and
\(1000-1000=0\) on side 2. All 25 other reductions are zero. Each
ellipsis below continues in steps of 70.
\begin{center}\small\rowstyle
\begin{tabular}{@{}lrrrrrrrrrr@{}}
\toprule
Bounds on either side&2&7&10&200&270&340&\(\cdots\)&760&830&1000\\
\midrule
\(Z_1\) scores for group 1&1&2&8&200&270&340&\(\cdots\)&760&830&1000\\
\(Z_2\) scores for group 1&0&3&8&10&250&320&\(\cdots\)&740&810&880\\
\bottomrule
\end{tabular}
\end{center}
Exchange the lower rows for group 2. On side 2 in \(\Pi_1\) the
tree requirement 10 fits under 200. The first indexed minus
requirement 250 uses 270 and the last, 880, uses the root bound.
This is why we waited for the longer lists before fixing the scores.

\subsection{When the two partitions can coexist}

Take \(d=R=1,e=0\), a root with one leaf \([2,3)\) on each side,
and quota \(p_1=1\). Then \(F=370\), \(t_1=t_2=2\) and \(n=9\).
Reduce 3 by one on side \(i\) and 370 by 370 on side \(\oth\) in
\(\Pi_i\). In order of increasing bound the scores are
\begin{center}
\begin{tabular}{@{}lccc@{}}
\toprule
&Bounds&\(\sigma_1\)&\(\sigma_2\)\\
\midrule
\(Z_1\)&\((2,200,370)\)&\((2,200,370)\)&\((0,3,250)\)\\
\(Z_2\)&\((2,200,370)\)&\((0,3,250)\)&\((2,200,370)\)\\
\bottomrule
\end{tabular}
\end{center}
Use \(\Pi_2\). Give its three \(Z_1\) triples to group 1. Their
score sums for group 1 are \(2-370+370=2,\ 200-3=197,\ 370-210=160\).
Give group 1 the \(Y_1\) triple as well, worth one since \(200-200=0\).
The other five agents take the remaining five triples of \(\Pi_2\).
No copy is needed.
\clearpage

\running{Allowing extra copies}
\section{What survives when we allow copies?}\label{sec:loss}

Fix an integer \(c\ge0\) and an MMS allocation using at most \(c\) extra copies.
We no longer know that every agent gets a triple, that every triple
has label sum 19, or that the triples are disjoint. We can recover
all three properties by setting aside a few recipients.

\begin{lemma}\label{lem:discard}
We can retain at least \(n-37c\) of the assigned bundles as pairwise
disjoint triples of label sum 19, with their original recipients.
\end{lemma}
\begin{proof}
Each bundle contains at least three goods. There are at most \(3n+c\)
occurrences in all, so at most \(c\) bundles contain more than three.
Set those aside.

The labels of the original goods sum to \(19n\). Every label is
nonnegative and an extra copy adds at most 16. Each remaining triple
has label sum at least 19. The sum of their excesses over 19 is at
most
\[
                 (19n+16c)-19(n-c)=35c .
\]
Because the labels are integers, at most \(35c\) triples have positive
excess. Set those aside too.

For each good still in use designate one occurrence to keep.
Remove every triple containing an undesignated occurrence.
There are at most \(c\) such occurrences, so we have set aside at
most \(c+35c+c=37c\) bundles in total.
\end{proof}

The excess calculation uses the counting method of
OpenAI~\cite[Lemmas~3.3--3.4]{openai} and
Doron-Arad~\cite[Claim~2.5]{doron}. With one copy, for example,
dropping a four-good bundle lowers the baseline for the triples by
19, while the copy adds at most 16 to the labels available. A copy
could also appear in two triples of sum 19. We must still set one
aside to count the shared goods only once.

\topic{Which high goods are missing?}
Call a good missing if it belongs to no retained triple.
Write \(q_s\) for the number of missing goods in \(Z_s\cup Y_s\)
and \(w\) for the number missing from \(W\). Each retained triple
uses exactly one high good. There are \(n\) such goods, so
\begin{equation}\label{eq:loss}
                      q=q_1+q_2,\qquad q+w\le37c .
\end{equation}
All subsequent counts refer to this same family of triples.

\subsection{Can the two sides split the best goods?}

A divider could give every best good to the same side. To analyze
an arbitrary allocation we must allow any division, as well as
missing goods and exchanges between the trees and the indices.
The next statement quantifies what remains of the conflict.

\begin{lemma}\label{lem:split}
There is a side \(s\) on which at most \(q_{\opp}\) retained \(Z_s\)
triples use a good in \(D^1\).
\end{lemma}

\clearpage
\begin{proof}[Proof of Lemma~\ref{lem:split}]
Take all the pairs between \(X_1^*\cup X_2^*\) and \(D^*\) in
retained triples. They are disjoint. By part 3 of Lemma~\ref{lem:lists}
there is a side \(k\) and a threshold \(u\in(0,10)\) with
\(\Delta_k(u)=d\) and no crossing there from this side.

Let \(m_0\) count the goods in \(X_k^*\) with requirement at most \(u\).
There are \(m_0+d\) goods in \(Z_k^*\) with bound at most \(u\).
At least \(m_0+d-q_k\) remain. Each of them, say \(z\), has distinct
partners \(x\in X_k\) and \(g\in D\) satisfying
\[
       r_i(x)-\tau(g)\le \sigma_i(z)\le b(z)\le u
\]
for its recipient's group \(i\), by~\eqref{eq:bound}.

Without a best good, only the \(m_0\) requirements just counted can
work. A zero reduction changes nothing. Any intermediate reduction
that made a larger tree requirement fit would cross \(u\). An indexed
requirement is at least 200 for either group and stays above 190
after any intermediate reduction.

Side \(k\) therefore needs at least \((m_0+d-q_k)-m_0=d-q_k\) best
goods. There are \(d\) of them. At most \(q_k\) remain for the
other side \(s=3-k\).
\end{proof}

The threshold argument forcing the largest reductions onto one
side comes from OpenAI~\cite[Lemmas~6.2--6.3]{openai}. The allowance
\(q_k\) accounts for missing high goods. If side 2 has the missed
threshold and \(q_2=2\), side 1 has at most two best goods across all
its retained triples. We may allow for these same two exceptions
at every index. Crucially, the side \(s\) stays fixed.

\subsection{Which exchanges between indices are possible?}

Fix this \(s\) and an index \(j\). Call the goods in \(X_{s,j}^+\)
and \(X_{s,j}^-\) \emph{current}. Count as \emph{earlier} all
\(X_s\) goods of smaller index and all \(m_s\) starred goods with
requirement at most ten. Their total is
\[
                  E_j=m_s+2(j-1)d .
\]
The rest are \emph{later}, including the starred requirements \(F\).
In Figure~\ref{fig:prefix} we had \(m_s=3,d=1,j=2\) and \(E_j=5\).

The following bounds hold for either group. The first uses the
spacing of 70 and \(F=b_R+170\). The others follow since
\(Y_{s,k}\) and a \(P_s\) together supply at most \(b_k+10+30\).
\begin{center}\rowstyle
\begin{tabular}{@{}lc@{}}
\toprule
Goods & Requirement or combined score\\
\midrule
Later \(X_s\)&\(\ge b_j+70\)\\
\(Y_{s,k}\) with \(k\le j\), together with \(P_s\)&\(\le b_j+40\)\\
\(Y_{s,k}\) with \(k< j\), together with \(P_s\)&\(\le b_j-30\)\\
\bottomrule
\end{tabular}
\end{center}
Thus none of these \(Y\)'s can take a later good, and an earlier
\(Y\) cannot take a current good. A \(Z_s\) with bound at most \(b_j\)
can take a later good only with a best good, since every other
reduction is less than ten.
\clearpage

\running{Counting recipients}
\section{How many triples need the same group?}\label{sec:count}

We count the first \(j\) indices together. A triple at the second
index may take a partner from the first, but that partner can
then serve no other triple. This use of a whole prefix follows
the count of displaced rows in OpenAI~\cite[Lemma~6.4]{openai}.

\subsection{Two counts at one index}

\topic{First count.}
Consider every \(Z_s\) good with bound at most \(b_j\) and every
\(Y_{s,k}\) good with \(k<j\). There are \(m_s\) small starred bounds,
because at threshold ten the starred lists have equal counts.
Before any losses our selection therefore contains
\[
                  m_s+jd+(j-1)d=E_j+d
\]
high goods. At most \(q_s\) are missing. Among the retained triples
at most \(E_j\) use an earlier \(X_s\) and at most \(q_{\opp}\) use
a best good by Lemma~\ref{lem:split}. After these exclusions there are
at least
\[
                  (E_j+d)-q_s-E_j-q_{\opp}=d-q
\]
triples. None can use a later partner. They must use current partners,
which an earlier \(Y\) cannot take. Thus they are \(Z_s\) triples
without a best good. By the first restriction in
Section~\ref{sec:scores}, each uses \(X_{s,j}^+\) and goes to \(N_s\).

\topic{Second count.}
Start again with the original retained family. Add the \(d\) goods
of \(Y_{s,j}\) to our selection of high goods. Allow for the same
missing goods, earlier partners and best goods. Also exclude triples
using any of the \(d\) current plus goods. At least
\[
                  (E_j+2d)-q_s-E_j-q_{\opp}-d=d-q
\]
triples remain. They use current minus goods. None of the selected
\(Z_s\)'s can use one without a best good. No earlier \(Y\) can use
one at all. The remaining triples must therefore be
\((Y_{s,j},X_{s,j}^-,P_s^+)\) going to \(N_s\), by the second
restriction. These triples contain no \(D\) good.

\subsection{Why the counts can be added}

The two selections overlap, as do the selections for different
indices. A triple counted in either lower bound has exactly
one \(X_s\) good. Its index tells us where we counted the triple.
Its sign tells us in which count. No triple contributes twice.

Summing over \(j\), we have at least
\[
                         U=R(d-q)=J-Rq
\]
recipients in \(N_s\) for \(Z_s\) and at least \(U\) more for \(Y_s\).
A single missing good could affect every prefix, which is why \(q\)
is multiplied by \(R\).

The counted \(Y_s\) triples use at least \(U\) of the \(J\) preferred
\(P_s^+\)'s. By the third restriction in Section~\ref{sec:scores},
at most \(J-U\) of the \(J-w\) retained \(W\) triples can go to
\(N_{\opp}\). At least \(U-w\) go to \(N_s\). These lower bounds
remain valid when negative.
\clearpage

\subsection{The inequality for the copy budget}\label{sec:necessary}

The three counts concern different classes of high goods. Each
recipient has only one bundle. Adding the counts gives
\begin{equation}\label{eq:three}
 \underbrace{U}_{Z_s}+\underbrace{U}_{Y_s}
    +\underbrace{(U-w)}_W\le |N_s|
    \le\left\lceil\frac n2\right\rceil\le\frac{5J+t+1}{2}.
\end{equation}
By~\eqref{eq:loss}, \(3Rq+w\le3R(q+w)\le111Rc\).
Substituting \(U=J-Rq\), we obtain
\[
            3J-111Rc\le3J-3Rq-w\le\frac{5J+t+1}{2}.
\]
Double both sides, subtract \(5J\), and use \(J=Rd\). Every MMS
allocation with at most \(c\) copies must satisfy
\begin{equation}\label{eq:necessary}
                 \boxed{\ R(d-222c)\le t+1\ } .
\end{equation}
The factor \(222=2\cdot3\cdot37\) comes from comparing with half
the population, counting three classes and setting aside at most
37 bundles per copy.

\subsection{Exactly one copy for 58 agents}\label{sec:one}

In Section~\ref{sec:58}, without copies we have \(q=w=0\) and \(U=10\).
Suppose side 2 receives the best good. The count in~\eqref{eq:three}
becomes
\begin{center}\rowstyle
\begin{tabular}{@{}lr@{}}
\toprule
Reason a triple needs group 1 & Minimum count\\
\midrule
\(Z_1\) uses a current plus without a best good&10\\
\(Y_1\) uses a current minus and a preferred \(P_1\)&10\\
\(W\) has only ordinary \(P_1\)'s left&10\\
\midrule
Recipients required in group 1&30\\
\bottomrule
\end{tabular}
\end{center}
There are 29 agents in group 1. If side 1 gets the best good,
we obtain the same contradiction in group 2.

One copy of the best good suffices. Give group 1 the 14 \(Z_2\)
and ten \(Y_2\) triples of \(\Pi_1\). Give group 2 the 14 \(Z_1\) and ten
\(Y_1\) triples of \(\Pi_2\). They use opposite sides, but each needs
the best good once. Use the original and a copy. The other 26
positions in \(D\) had score zero in their respective partitions.
Fill them with any 26 distinct remaining \(D\) goods. No value falls.

Both preferred halves of \(P_1,P_2\) are still available. Give each
\(W\) one good from each. Every such triple has score
\(-30+10+30=10\) for both groups. Give five to each, bringing both
counts to \(14+10+5=29\).

\topic{Why not repeat the whole example?}
Take two identical sets of 174 goods and two groups of 58 agents.
Each group could take a whole set and use its own partition.
No copy would be needed. Instead, we repeat the indices while keeping
one pair of trees. All indices then face the shortage on the same side.
\clearpage

\running{Choosing the parameters}
\section{How large an instance do we need?}\label{sec:size}

\subsection{Given the copy budget}

Fix an integer \(c\ge0\). Take \(d=222c+1\), and choose the trees
and quotas for that \(d\). Set \(e=0\). Now \(t=t_1^*+t_2^*\) and
\(p\) are fixed. Take \(R\) so large that \(Rd\ge p\) and \(R>t+1\).
An MMS allocation within the budget would give \(R\le t+1\)
by~\eqref{eq:necessary}, a contradiction.

In particular \(d=223\) rules out a single extra copy, answering
Akrami et al.~\cite[Section~1.2]{akrami}. The number 223 counts
the best goods in \(D\). The population is \(5Rd+t\). Its size
comes first from the trees, which grow very rapidly with \(d\), and
then from the need to outnumber one group despite the \(t\) extra
triples. This argument gives no minimality claim.

For example, with one copy our three counts give
\(3J-111R=558R\) recipients when \(d=223\). The larger group has
at most
\[
          \frac{1115R+t+1}{2}=557.5R+\frac{t+1}{2}
\]
agents. The excess of \(R/2\) over the first term must cover the
remaining \((t+1)/2\). This is exactly why we took \(R>t+1\).

\subsection{Given the number of agents}

\begin{proof}[Proof of Theorem~\ref{thm:main}]
For each \(d\ge2\) use the particular trees in Appendix~\ref{app:trees}.
Let \(t_*=t_1^*+t_2^*\), and define
\begin{equation}\label{eq:threshold}
                 n_0(d)=t_*+5d(t_*+5d+p+1).
\end{equation}
For \(n\ge n_0(d)\), divide \(n-t_*\) by \(5d\). The quotient \(R\)
and remainder \(e\) satisfy
\[
              n-t_*=5dR+e,\qquad 0\le e<5d.
\]
Use the \(e\) extra entries on side 1. Now \(t=t_*+e\) and the
population in~\eqref{eq:population} is exactly \(n\). Also
\(R\ge t_*+5d+p+1>t+1\) and \(Rd\ge p\). The preceding construction
supplies the valuations and partitions for the given \(\varepsilon\).

Let \(c\) be the actual copy count in any MMS allocation.
By~\eqref{eq:necessary},
\[
                   d-222c\le(t+1)/R<1.
\]
The left side is an integer, so \(c\ge d/222\).

Appendix~\ref{app:growth} proves \(\logs n_0(d)\le2d+1\).
Set \(L_*=\logs n\ge6\) and choose \(d=\lfloor(L_*-2)/2\rfloor\).
Then \(d\ge2\) and \(L_*-3\le2d\le L_*-2\). In particular
\(\logs n_0(d)\le2d+1<L_*\). The strict inequality implies
\(n>n_0(d)\), even though the iterated logarithm is constant over
long intervals. We conclude that
\[
                  c\ge\frac d{222}\ge\frac{\logs n-3}{444}.
                  \qedhere
\]
\end{proof}
\clearpage

\running{Common rankings and an upper bound}
\section{From ranks back to goods, with copies}\label{app:order}

In the \emph{ordered instance}, good \(j\) is worth each agent's
\(j\)th largest value. Sorting a row preserves all its maximin shares.
How can we deliver the ranks promised by an allocation?

Without copies, Bouveret and Lema\^{i}tre~\cite[Proposition~14]{bl}
let agents pick in order of the promised ranks. Copies make this
rule unreliable. In Example~C.2 of Akrami et al.~\cite{akrami},
each good may go to two agents. Read the rankings from best to worst.
\begin{center}
\renewcommand{\arraystretch}{1.16}
\begin{tabular}{@{}lccc@{}}
\toprule
Agent & Ranking & Promised ranks & A possible allocation\\
\midrule
\(a\)&\(x,y,z\)&\(1,2,3\)&\(x,y,z\)\\
\(b\)&\(z,y,x\)&\(1\)&\(z\)\\
\(c\)&\(z,y,x\)&\(2,3\)&\(y,x\)\\
\bottomrule
\end{tabular}
\end{center}
If \(b\) takes \(z\) for rank one and \(c\) takes the other \(z\) for
rank two, \(a\) cannot get all three goods. Giving \(c\) the promised
\(y,x\) instead saves one \(z\) for \(a\).

Akrami et al.~\cite[Section~1.1 and Proposition~4.1]{akrami} proved
a reduction when the \(t\) best ranks are copied once each and their
\(2t\) occurrences go to different agents. They asked whether the
reduction works in general.

\begin{proposition}\label{prop:order}
For additive valuations, every allocation in the ordered instance
can be converted in polynomial time to an allocation of the original
goods. Each agent receives the same number of goods, each at least
as good as its corresponding promise. Neither the total number of
extra copies nor the largest number of recipients of a good increases.
\end{proposition}

\begin{proof}
Start with one column per original good. Sort every row using the
same sequence of comparisons. For example, make \(m\) passes from
left to right, each time putting the larger of two adjacent entries
on the left. Start with the given allocation of the sorted columns
and undo the comparisons in reverse order.

Consider one comparison of columns \(x,y\). Leave agents holding
both or neither as they are. Among the others, suppose \(p\) hold
only the left column and \(q\) only the right. The first \(p\) are
owed the larger of their two entries. The other \(q\) can take either.
Pair as many agents from opposite lists as possible. In each pair
give the first agent their better column in the table before the
comparison, and the second agent the other column. Give every
unpaired agent their better column. Break ties arbitrarily.

Write \(t\) for the number holding both columns. Each pair uses
both columns once, so each new column count lies between the two old
counts \(t+p\) and \(t+q\). Thus the larger count cannot increase
and the number of used columns cannot decrease. The copy count is
the total number of occurrences minus the number of used columns.
The first term stays fixed, so the copy count cannot increase.

For agents holding both columns, match entries in order of value.
Composing the matchings gives each agent a different good for each
promise, in \(O(nm^2)\) operations over all comparisons.
\end{proof}

The copied goods may change. If every rank was used, so is every
good, and the copy count stays fixed. Sorting the two valuations
in Theorem~\ref{thm:main} preserves each partition after relabeling.
Any cheaper allocation would transfer back. Thus both lower bounds
hold even with a common ranking, allowing ties.

\clearpage
\section{An upper bound when every divider can use triples}\label{app:round}

Having \(3n\) goods need not give an MMS partition into triples.
For six goods worth \(5,1,1,1,1,1\), the two-bundle share is five.
Every division into triples leaves a triple worth three.

\begin{proposition}\label{prop:round}
If every agent has an MMS partition into triples, then \(O(\log n)\)
extra copies suffice, with at most one extra copy per good. The agents
may all have different additive valuations.
\end{proposition}

We count how many requests compete for the first \(k\) ranks, for each
\(k\). A small excess for every \(k\) will let us set aside a few agents
and serve all the others without copies. We use the prefix counts
of Feige and Grinberg~\cite[Lemma~2.2 and
Appendix~A]{fg} and round in blocks as in Eisenbrand, P\'alv\"olgyi
and Rothvo\ss~\cite[Theorem~8]{epr}.

\begin{proof}
Work with ranks by Proposition~\ref{prop:order}. For each agent fix
an MMS partition into triples. Choosing a triple requests three ranks.
Any rank at most \(j\) fills a request for \(j\). We choose one triple
per agent so that for each \(k\) at most \(k+D\) requests are for
ranks \(1,\ldots,k\), where \(D=6\lceil\log_{4/3}(4n)\rceil\).

\textbf{Starting weights.}
Give each of the \(n\) choices of each agent a variable of weight
\(1/n\). The weights for any agent sum to one. Each rank occurs once
in each partition, so its total weight is one as well. Keep these
\(n+3n\) sums fixed and take an extreme point with all weights in
\([0,1]\). At most \(4n\) weights are strictly between zero and one.
Indeed, if there were more, their columns in the equations would be
linearly dependent. A small move in either direction along a dependence
would give two feasible points with the given point as their midpoint.

\textbf{One round.}
Freeze all integral weights. If \(f>0\) fractional weights remain,
list their \(3f\) requests in increasing order of rank, breaking ties
arbitrarily. Split the list into consecutive blocks of twelve, with
possibly a shorter last block. Preserve the sum of the weights in
each full block, counting a weight once per request there. Also
preserve each agent's sum. The final short block then keeps its sum
too, since every fractional variable occurs three times in the list.

Take an extreme point subject to these equations and the same
bounds. There are at most \(f/4\) full blocks and at most \(f/2\)
agents with fractional weights, since one fractional weight alone
cannot complete an integral sum. The same dependence argument leaves
at most \(3f/4\) fractional weights.

A prefix ending at rank \(k\) cuts at most one block. The change in
its total weight is at most six. Indeed, the two pieces of that block
change by opposite amounts, and the shorter piece has at most six
requests. After at most \(\lceil\log_{4/3}(4n)\rceil\) rounds at most
one fractional weight remains, hence none. The initial prefix weight
was \(k\), giving the promised bound.

\textbf{Filling the requests.}
If \(n\le3D\), the \(n-2\) bound of Akrami
et al.~\cite[Theorem~3.6]{akrami} suffices. Otherwise set aside the
agents making the first \(D\) requests in rank order. Remove all
their requests. Of the \(s\le k+D\) requests for the first \(k\)
ranks, we removed at least \(\min(s,D)\). At most \(k\) remain. In order, give the \(j\)th remaining request rank
\(j\), which is at least as good as requested.

For the at most \(D\) agents set aside, choose triples from their
own partitions disjoint from one another. At each step fewer than
\(3D<n\) goods have been chosen in this second stage, so some triple
avoids them all. Only goods used in both stages need copying. There
are at most \(3D\) such goods, each copied once.
\end{proof}

\clearpage
\running{Consequences and questions}
\section{The cost of closing a shortfall}\label{sec:close}

\subsection{Does a smaller loss mean an easier repair?}

In the instances of Theorem~\ref{thm:main}, any division into
triples gives every agent more than \(1-3\varepsilon\), however the
triples are assigned. For \(\varepsilon<1/15\) every triple beats
every pair. Such a division is even \emph{envy-free up to any good}
(EFX). No agent prefers someone else's bundle after any one good
is removed from it. For agents with a common ranking, Akrami and
Reichert~\cite[Theorem~1]{ar} give EFX together with the
\(1\)-out-of-\(\lceil3n/2\rceil\) guarantee. Here, even with a common
ranking, exact MMS can require arbitrarily many copies.

Feige and Grinberg~\cite[Theorem~1.1 and Sections~2--3]{shortfall}
give instances with two nearly equal groups and \(4n\) goods for every sufficiently
large \(n\) such that some agent receives at most
\(1-1/(96\log_2 n)\) times their share in every disjoint allocation.
Taking \(\varepsilon<1/(288\log_2 n)\) makes our loss smaller.
We can also equalize the number of goods by adding \(n\) goods worth
zero to everyone. Deleting such goods from any bundle leaves its
value unchanged, so neither the shares nor the minimum cost changes.
\ifcomparison

Yet we can repair every balanced example for goods in that
construction by copying \emph{any one} positive-valued good. In both
examples for goods given by Ezra and Garbuz~\cite[Theorems~1--2]{eg}, any
prescribed good works. Appendix~\ref{app:comparison} gives the allocations.
\fi

\subsection{How many copies can triples require?}

With two additive valuations and \(3n\) goods, the worst-case cost
lies between \(\Omega(\logs n)\) and \(O(\log^2 n)\) by
Theorem~\ref{thm:main} and Feige and Grinberg~\cite[Corollary~6.2]{fg}.
If each group has an MMS partition into triples, the same lower bound
holds and Proposition~\ref{prop:round} reduces the upper bound to
\(O(\log n)\). What is the rate of growth in this case? Does the
same upper bound hold for all instances on \(3n\) goods?

\subsection*{Acknowledgments}

I thank Kiana Razavi and Ghazal Sayyadfar for their discussions and
suggestions during the search for the counterexample.

\subsection*{Declaration on the use of large language models}

The author guided OpenAI's Codex in finding the counterexample.
Codex helped adapt the competing trees to allocation, derive the copy
and ordinal bounds, and correct earlier versions of the counting
argument. \ifprices It derived the AnyPrice bounds in Appendix~\ref{app:aps}
from the cited results and the ordinal construction.\fi

The author simplified the proofs and chose the sequence of examples
to explain why the construction needs each class of goods. The author
takes responsibility for the results and their presentation.

\clearpage

\appendix
\running{The tree construction}
\section{Growing the two trees}\label{app:trees}

We give the construction of OpenAI~\cite[Lemma~2.1]{openai} with
a uniform number of continuations in each phase. This change to
their equation~(2.4) makes the size calculation in
Appendix~\ref{app:growth} particularly simple.

\begin{proof}[Proof of Lemma~\ref{lem:trees}]
First construct a single auxiliary tree. We color some vertices red
or blue while growing it. These colors are fixed before anyone
chooses any marks.

\topic{One phase.}
Start with a root. If the current leaves \(u_1,\ldots,u_K\) all have
depth \(h\), add \(K\) levels. Give the \(i\)th new level the quota
\(p_{h+i}=2^{i-1}\). From \(u_i\) grow \(2^i\) paths of length \(i\)
that meet only at \(u_i\). Color half their endpoints red and half
blue. For \(i<K\) grow \(2^K\) paths of length \(K-i\) from each
colored endpoint, meeting only at that endpoint. Use fresh vertices
throughout. All new leaves have depth \(h+K\). Leave all other new
vertices uncolored. Repeat for \(f=2d-1\) phases.

\begin{center}
\begin{tikzpicture}[font=\small,x=1cm,y=1cm]
\foreach \x/\nn in {0/1,6.85/2}{
\node[vertex,label=above:{\(u_{\nn}\)}] at (\x,2.2) {};}
\foreach \x/\col in {-1.47/accent,1.47/ink}{
\draw[edge] (0,2.2)--(\x,1.1);
\foreach \y in {-1.05,-.35,.35,1.05}{
\draw[edge] (\x,1.1)--(\x+\y,0);
\node[vertex] at (\x+\y,0) {};}
\fill[\col] (\x,1.1) circle (3.1pt);}
\foreach \x/\col in {4.6/accent,6.1/accent,7.6/ink,9.1/ink}{
\draw[edge](6.85,2.2)--(\x,0);
\node[vertex] at ({(6.85+\x)/2},1.1) {};
\fill[\col] (\x,0) circle (3.1pt);}
\node[vertex] at (0,2.2) {};
\node[vertex] at (6.85,2.2) {};
\node[below,font=\sffamily\footnotesize,text=quiet] at (0,-.17){Four continuations per endpoint};
\node[below,font=\sffamily\footnotesize,text=quiet] at (6.85,-.17){Four colored endpoints};
\end{tikzpicture}
\figline{fig:grow}{The first phase makes two leaves. In the second phase, shown here, the quotas are one and two. Only the new colors are shown.}
\end{center}

\topic{An unmarked path through every phase.}
Suppose an unmarked path reaches \(u_i\). The first \(i\) levels
of this phase allow just \(1+2+\cdots+2^{i-1}=2^i-1\) marks.
The \(2^i\) paths starting at \(u_i\) are disjoint after \(u_i\),
so one reaches a colored vertex without a mark. If more levels remain,
the quota for the entire phase is \(2^K-1\), and this vertex has
\(2^K\) continuations. At least one is untouched. Starting at the
unmarked root, continue this way to a final leaf.

\topic{Two trees.}
Each full path has one color per phase. Since \(f=2d-1\), exactly
one color occurs at least \(d\) times. In one copy keep the union of
the full paths with a red majority to form \(T_1\). In a second copy
keep those with a blue majority to form \(T_2\). Either color can be
chosen in every phase, so both trees are nonempty. Each remaining
leaf is at the original final depth.

At depth \(h+i\) only the paths from \(u_i\) add colored vertices,
\(2^{i-1}\) of each color before pruning. Thus we may mark every red
vertex in \(T_1\) alone or every blue vertex in \(T_2\) alone. Each
retained path then gets at least \(d\) marks. Project any shared
marking back onto the auxiliary tree, merging duplicates. The quotas
still hold. An unmarked full path in the auxiliary tree belongs to
one of the two trees and is unmarked there as well.
\end{proof}

\clearpage
\running{The size of the instance}
\section{How the number of agents grows}\label{app:growth}

For \(d\ge2\) we need the estimate
\[
                        \logs n_0(d)\le2d+1
\]
for the threshold in~\eqref{eq:threshold}. See also Doron-Arad~\cite[Section~3]{doron}
and Song~\cite{song} for related quantitative bounds in bin packing. We count the vertices used in Appendix~\ref{app:trees}
directly.

\subsection*{Leaves and quotas}

Let \(K_j\) be the number of auxiliary leaves after \(j\) phases.
Start with \(K_0=1\). When \(K=K_j\), each \(u_i\) with \(i<K\)
gives \(2^i2^K\) leaves, and \(u_K\) gives \(2^K\). Consequently
\[
 K_{j+1}=\sum_{i=1}^{K-1}2^i2^K+2^K=4^K-2^K,\qquad
             2^{K_j}\le K_{j+1}\le 4^{K_j}.
\]
Already for \(d=2\) there are three phases.
\begin{center}\rowstyle
\begin{tabular}{@{}lrrr@{}}
\toprule
Phase & Leaves at start & Quota added & Leaves at end\\
\midrule
1 & 1 & 1 & 2\\
2 & 2 & 3 & 12\\
3 & 12 & \(4\,095\) & \(16\,773\,120\)\\
\bottomrule
\end{tabular}
\end{center}

Put \(S=K_f\), where \(f=2d-1\). A phase adds \(K\) levels and
its quotas sum to \(2^K-1\). Since \(K\le2^K-1\) and
\(K_{j+1}=2^K(2^K-1)\), we have
\(K_j\le2^{K_j}-1\le K_{j+1}-K_j\). Summing gives
\[
 d\le f\le h_*=\sum_{j=0}^{f-1}K_j
       \le p=\sum_{j=0}^{f-1}(2^{K_j}-1)\le S-1 .
\]

\subsection*{Vertices and the threshold}

The two trees partition the \(S\) final leaves according to their
majority colors. At a fixed depth choose a descendant leaf for each
vertex, counting a leaf as its own descendant. These leaves are
distinct even across the two trees. There are at most \(S\) vertices
in all at that depth. Thus
\[
 t_*=d(|T_1|+|T_2|)\le d(h_*+1)S\le S^3,\qquad
 n_0(d)\le S^3+5S(S^3+6S+1)\le128 S^4 .
\]
Write \(V_j=128K_j^4\). The recurrence gives
\[
       \log_2 V_{j+1}\le 7+8K_j\le V_j,\qquad
       \logs V_{j+1}\le1+\logs V_j .
\]
Since \(K_3\le4^{12}=2^{24}\), we have \(V_3\le2^{103}\) and
\(\logs V_3\le5\). Indeed \(103<2^{16}\) and \(\logs 16=3\).
As \(f\ge3\),
\[
             \logs n_0(d)\le\logs V_f\le5+(f-3)=2d+1 .
\]
\clearpage

\running{Other valuations and recipients}
\section{The same partitions, three different copy counts}\label{sec:grid}

We adapt two examples of Akrami et al.~\cite[Theorem~3.1 and
Proposition~3.14]{akrami} to two groups of sizes \(n_1\le n_2\),
where \(n_1+n_2=n\) and \(n_1\ge1\). Arrange \(n^2\) goods in a square.
A \emph{line} means a row for the first group and a column for the second.

In all three cases each good is worth one and each agent's lines
form an MMS partition with share \(n\). For \(n_1=n_2=2\), each
array shows an optimal allocation. An entry counts the agents
receiving that good. An entry of two means one copy.
\begin{center}
\begin{tikzpicture}[x=1cm,y=1cm,font=\small]
\foreach \off/\kind/\count in {0/XOS/4 copies,4.9/Submodular/2 copies,9.8/Additive/0 copies}{
  \begin{scope}[shift={(\off,0)}]
  \node[font=\small\bfseries] at (1.28,2.12) {\kind};
  \foreach \i in {1,...,4}{
    \foreach \j in {1,...,4}{
      \pgfmathtruncatemacro{\uses}{\off==0 ? (\i<=2)+(\j<=2) : (1+(\off<6)*(\i==\j)*(\i<=2))}
      \ifcase\uses \def\bg{black!4}\def\fg{quiet}\or
         \def\bg{white}\def\fg{black}\or
         \def\bg{ink!16}\def\fg{ink}\fi
      \path[fill=\bg] ({.64*(\j-1)},{.46*(4-\i)}) rectangle ++(.64,.46);
      \node[text=\fg] at ({.64*(\j-.5)},{.46*(4.5-\i)}) {\ifnum\uses=2\bfseries\fi\uses};
    }}
  \draw[draw=quiet!52,step=1,xstep=.64,ystep=.46,line width=.28pt] (0,0) grid (2.56,1.84);
  \node[text=ink,font=\small\sffamily] at (1.28,-.29) {\count};
  \end{scope}
}
\end{tikzpicture}
\end{center}

\noindent\textbf{XOS.}
Value a bundle by the largest number of its goods on one line.
The share is \(n\), the largest possible value. Each agent needs
a full line. Keep just one per agent, giving \(n^2\) occurrences.
At least \(n-n_1\) rows and \(n-n_2\) columns are unchosen.
Their intersections leave at least
\((n-n_1)(n-n_2)=n_1n_2\) goods unused, so we need at least
\(n_1n_2\) copies. Choosing distinct rows and distinct columns
attains this bound.

In fact, for any two valuations on \(m\) goods, at most
\(\lfloor mn_1n_2/n^2\rfloor\) copies suffice. Choose \(n_i\) distinct bundles uniformly from group
\(i\)'s MMS partition, independently across groups. A good costs one
copy if both groups use it and zero otherwise. Its expected cost is
\((n_1/n)(n_2/n)\). Some choice costs at most the sum of these
expectations. Since the cost is an integer, we can round down.

The square also explains the failure of ordinal guarantees for
XOS valuations~\cite[Main Theorem~4]{akrami}. Keep the \(n\) agents and, for any
\(r\ge n\), use an \(r\)-by-\(r\) square. Each \(1\)-out-of-\(r\) share is \(r\).
A full row and a full column cannot be disjoint.

\textbf{Submodular.}
Now give a bundle of fewer than \(n\) goods its size as its value.
A bundle of size \(n\) is worth \(n\) if it is a line and
\(n-\tfrac12\) otherwise. Every larger bundle is worth \(n\).
This valuation is \emph{submodular}, meaning that the gain from
adding a good cannot increase as the bundle grows. The first \(n-1\)
gains are one. The next is one or a half. The next is at most a half,
and all later gains are zero.

Give the second group the first \(n_2\) columns. Give each agent
in the first group one of the remaining \(n_1\) columns and a copy
of a distinct good from the first \(n_2\) columns. Each of these
agents now has \(n+1\) goods. This costs \(n_1\) copies.

Everyone needs at least \(n\) goods. With fewer than \(n_1\)
copies, at most \(n_1-1\) agents could have more. At least \(n_2+1\)
agents would need full lines, including both rows and columns.
List a row first and a column second. Every line after the first
meets an earlier line, requiring at least \(n_2\ge n_1\) copies in all.

Akrami et al.~\cite[Proposition~3.14]{akrami} obtain \(n-1\) as a lower
bound by applying this rule to the strings in Section~\ref{sec:augmentation}.
A line for agent \(i\) consists of all \(n^{n-1}\) strings with a given
letter in position \(i\). Two lines for different agents share
\(n^{n-2}\ge n-1\) goods. If at most one agent gets a line, at
least \(n-1\) agents need more than \(n^{n-1}\) goods each.

\textbf{Additive.}
If every bundle is worth its size, give each agent a different row.
In our proof we have to rule out such rearrangements using only
the values of individual goods.

\clearpage
\section{Which agents can receive a full share?}\label{sec:selection}

Return to the eleven goods in Section~\ref{sec:example}. Add a fifth
agent who uses \(v_1\). We now have three agents of the first type
and two of the second. Choose four to receive the goods. There are
only two ways the four can split between the groups.

\begin{center}
\renewcommand{\arraystretch}{1.35}
\begin{tabular}{@{}cccc@{}}
\toprule
\multicolumn{2}{c}{Recipients} & \multicolumn{2}{c}{Can all four meet the target without copies?}\\
\cmidrule(r){1-2}\cmidrule(l){3-4}
\(v_1\)&\(v_2\)& Five bundles, target \(16\) & Four bundles, target \(21\)\\
\midrule
\(2\)&\(2\)& Yes & No\\
\(3\)&\(1\)& Yes & Yes\\
\bottomrule
\end{tabular}
\end{center}
The first row is the original example of Ezra and
Garbuz~\cite[Section~3]{eg}. In the second row give \(abc,def,ghi\)
to the three agents using \(v_1\) and \(jk\) to the agent using
\(v_2\). They receive \(21,21,21,24\).
All five choices of four agents work at \(16\). Only two work at
\(21\), namely those that leave out one of the two agents using \(v_2\).

\textbf{Prescribing the recipients.}
In the \((\alpha,\beta)\)-MMS guarantee of Hosseini and
Searns~\cite[Section~3]{hs}, any prescribed \(\lfloor\alpha r\rfloor\)
of \(r\) agents must receive at least \(\beta\) times their original
shares. They proved this for \((2/3,1)\)~\cite[Theorem~3]{hs}.
Section~\ref{sec:subset} and Feige and Grinberg~\cite[Theorem~2.1]{fg}
let us prescribe all but \(O(\log^2 r)\) agents. Indeed, if
\(n+C\log^2 n\) bundles suffice, take
\(n=r-\lceil C\log^2 r\rceil\) for large \(r\).

\textbf{Choosing the recipients.}
Feige and Grinberg~\cite[Theorem~1.1]{fg} call the \(r-n\) extra
candidates \emph{agent redundancy} when we can choose the \(n\)
recipients and use their \emph{\(n\)-bundle} shares. For fixed
\(\lambda>0\) and \(0<\rho<1\), if \(r\ge(1+\lambda)n\) and \(n\)
is sufficiently large, we can choose \(n\) agents so that each
chosen agent \(a\) gets at least \(\rho\mu_a^{(n)}\). Their later work~\cite{fglimit} and Lin
et al.~\cite{lin} give this approximation even with \(r=n\).

For exact shares, Feige and Grinberg~\cite[Section~3.1]{shortfall}
give a pool of \(3b-3\) agents of each type, where \(b\) is a power
of two at least four. Choose \(n=4b-2\) recipients. Their proof
requires at least \(3b-2\) recipients of one type, one more than
the entire pool can supply. In particular, no choice of 14 out of
18 works when \(b=4\).

In Corollary~\ref{cor:ordinal} there are fewer extra candidates.
But if \(r=n+h\), \(\logs r\ge6\) and \(1332h<\logs r-3\), no choice
of \(n\) works even at the lower targets \(\mu_a^{(r)}\).

\topic{Can a lottery spread the shortfall?}

Choose \(k\) of the \(n\) agents uniformly at random, then give
those agents their full \(n\)-bundle shares~\cite[Remark~1]{hs}.
If every such set can be served, each agent falls short with
probability at most \(1-k/n\). The bound for prescribed recipients makes this \(O(\log^2 n/n)\). Ezra and Garbuz~\cite[Corollary~1.2]{ezra}
also require that each agent receive at least \(u_a(M)/n\) in
expectation. With that requirement they obtain a failure probability
of at most \(O((\log n/n)^{1/3})\) for each agent. Their
Corollary~1.3 gives another lottery with the same guarantee in
expectation. In every outcome everyone receives at least their
\(1\)-out-of-\(r\) share for \(r=n+O(n^{2/3}(\log n)^{1/3})\).

In Theorem~\ref{thm:main}, every disjoint allocation leaves at least
\((\logs n-3)/1332\) agents below their share by~\eqref{eq:people}.
For any lottery over disjoint allocations the sum of the agents' failure probabilities is
the expected number who fall short. Some agent therefore falls
short with probability at least \((\logs n-3)/(1332n)\).

\ifcomparison
\clearpage
\fancyfoot[L]{\lhtext{Comparison of examples}}
\section{How much does one copy repair?}\label{app:comparison}
\subsection*{The examples of Ezra and Garbuz}

Suppose someone else chooses which good we may copy.
In the eleven-good example of Section~\ref{sec:example}, group 2
values \(abc,def,ghi\) at \(20\) each and \(jk\) at \(24\). Of the
first three bundles, give group 2 one that avoids the good to be
copied. A copy raises its value to at least \(21\). Group 2 also
gets \(jk\), and group 1 gets the remaining two bundles.

\begin{proposition}\label{prop:eg}
In the additive goods examples of Ezra and
Garbuz~\cite[Theorems~1 and~2]{eg}, one extra copy of \emph{any}
prescribed good suffices to meet every maximin share.
\end{proposition}
\begin{proof}
It remains to consider their large instances. We use the partition in
their Lemma~6. We reproduce the data needed to check how much each
bundle is worth to an agent who did not make the partition.

They take \(n\ge2^{16}\) and \(k=8\lceil\log_2 n\rceil\ge128\).
Each agent has a set of \(k\) labels from \(\{0,\ldots,2k-1\}\).
For an agent with set \(S\), each good \(g\) has value
\(3w(g)+\rho_S(g)\). The weights \(w\) are the same for all agents.
Write \(H=17k^2\), \(T=4kH\), \(x_j=k(6k+j)\) and
\(U=7k^3-k^2/2\). The label sets satisfy
\(\sum_{j\in S}x_j=U\). The common share is \(3T\).

\begin{center}
\small
\renewcommand{\arraystretch}{1.16}
\begin{tabular}{@{}lccc@{}}
\toprule
Good & Number & Weight & Correction for \(S\)\\
\midrule
\(P\) & 1 & \(T-U\) & \(0\)\\
\(Q\) & 1 & \(T-kH+U\) & \(-k\)\\
\(X_j\) & \(2k\) & \(x_j\) & \(-1\) if \(j\notin S\), else \(0\)\\
\(Y_j\) & \(2k\) & \(H-x_j\) & \(1\) if \(j\in S\), else \(0\)\\
\(Z_j\) & \(2k\) & \(T-H\) & \(1\)\\
\(G\) & \(k\) & \(H\) & \(-1\)\\
\(D\) & \(n-2k-2\) & \(T\) & \(0\)\\
\bottomrule
\end{tabular}
\end{center}

Pick any agent as divider, with label set \(S\). For each \(j\in S\)
put \(Z_j\) with a different \(G\). For \(j\notin S\) use
\(\{Z_j,X_j,Y_j\}\). Put each \(D\) on its own. These \(n-2\)
bundles have weight \(T\) and nonnegative correction for \emph{every}
agent. For example, the \(+1\) on \(Z_j\) covers even a \(-1\)
on \(X_j\).

The two remaining bundles are
\[
 B_P=\{P\}\cup\{X_j:j\in S\},\qquad
 B_Q=\{Q\}\cup\{Y_j:j\in S\}.
\]
Each has weight \(T\). To the divider both are worth \(3T\).
To an agent with set \(S'\), each is worth \(3T-|S\setminus S'|\),
so the loss is at most \(k\).

Choose one of these two bundles that avoids the prescribed good.
Give it to another agent with a copy of that good. Every good is worth
at least \(18k^2-1>k\), by the table. Give the other special bundle
to the divider and distribute the remaining bundles in any order.
\end{proof}

The original examples admit no disjoint MMS allocation. Thus one
copy is also necessary.

\clearpage
\subsection*{The examples of Feige and Grinberg}

In the examples of Feige and Grinberg~\cite[Sections~2 and~3]{shortfall},
a disjoint allocation meeting all shares would force most bundles
to go to one group. After we copy a good, we can give two of the
first four bundles to each group. This leaves one triple of each kind
at the next level, enough to keep the remaining counts balanced.

\begin{proposition}\label{prop:fg}
In the balanced goods examples of Feige and Grinberg~\cite[Theorems~2.1
and~1.1]{shortfall}, one extra copy of any prescribed positive-valued
good suffices for an MMS allocation. Here balanced means that the
group sizes differ by at most one.
\end{proposition}

\medskip
\noindent\textbf{The goods.}
We describe the two families together. In the first, \(b=2^\ell\)
for an integer \(\ell\ge1\) and \(n=4b-2\). In the second, \(n\ge14\),
\(b=\lfloor(n+2)/4\rfloor\) and \(\ell=\lceil\log_2 b\rceil\).
In either case write
\[
 \Delta=n-(4b-2),\quad W=24\ell+17,\quad \mu=4W-3 .
\]
The two valuations are indexed here by \(\tau=0,1\). Each good
has a weight \(w\) and deductions \(d_0,d_1\). Its value to group
\(\tau\) is \(4w-d_\tau\). Feige and Grinberg prove that the MMS is
\(\mu\) and that no disjoint allocation attains it for both groups
together~\cite[Lemmas~2.2--2.3 and Section~3]{shortfall}.

At each level \(k=0,\ldots,\ell\) there are three kinds of main
goods. We write \(A_k,S_k,L_k\) for an average, small or large
good at that level, respectively. Put \(e_{\tau k}=0\) if \(\tau\)
and \(k\) have the same parity and \(e_{\tau k}=1\) otherwise.
The other goods used to complete bundles are called fillers.
\begin{center}
\renewcommand{\arraystretch}{1.1}
\begin{tabular}{@{}lcc@{}}
\toprule
Good & Weight \(w\) & Deduction \(d_\tau\)\\
\midrule
\(A_k\) & \(8k+3\) & \(e_{\tau k}\)\\
\(S_k,\ L_k\) & \(8k+2,\ 8k+5\), respectively & \(1-e_{\tau k}\)\\
Top filler \(T\) & \(W-9\) & \(3\)\\
Intermediate filler \(I_k\) & \(W-9-8k-16(k+1)\) & \(2\)\\
Bottom filler \(B_k\) & \(W-9-24k\) & \(0\)\\
\bottomrule
\end{tabular}
\end{center}

\noindent\textbf{How many of each kind?}
Group the main goods into triples of two forms,
\[
             P_k=(A_k,A_k,A_k),\qquad Q_k=(S_k,S_k,L_k).
\]
Repeated letters denote distinct goods. We will break some of these
triples apart. To count the fillers, put
\[
 c_k=2^k\quad(0\le k\le\ell-2),\qquad
 c_{\ell-1}=b-2^{\ell-1},\qquad c_\ell=0 .
\]
Thus \(c_0=1\), including when \(\ell=1\), and
\(\sum_{k=0}^{\ell-1}c_k=b-1\). In this notation Feige and Grinberg~\cite[Sections~2.1 and~3.2]{shortfall}
use the following goods.
\begin{itemize}\setlength{\itemsep}{1pt}\setlength{\topsep}{3pt}
\item At level zero there are \(T\), one \(P_0\) and one \(Q_0\).
At each \(1\le k\le\ell\) there are \(2c_{k-1}\) triples of each kind.
\item There are \(3c_k\) intermediate fillers \(I_k\) at \(0\le k<\ell\)
and \(2c_{k-1}-c_k\) bottom fillers \(B_k\) at \(1\le k\le\ell\).
\end{itemize}
The number of bottom fillers is \(b\). The remaining goods are
\(\Delta\) goods each worth \(\mu\) to both groups and \(3\Delta\)
goods worth zero. We can leave the latter unused.

\clearpage
\begin{proof}[Proof of Proposition~\ref{prop:fg}]
First suppose we can choose which good to copy. Use the top filler
and the three intermediate fillers at level zero as follows.
\begin{center}
\small
\renewcommand{\arraystretch}{1.09}
\begin{tabular}{@{}clccc@{}}
\toprule
Group & Bundle & Weight & Deduction & Value to recipient\\
\midrule
\(0\)&\(T,\ A_0,\ A_0,\ A_0\)& \(W\)&\(3\)&\(\mu\)\\
\(0\)&\(I_0,\ S_0,\ S_1,\ L_1\)& \(W\)&\(3\)&\(\mu\)\\
\(1\)&\(I_0,\ A_0,\ A_1,\ A_1\)& \(W\)&\(3\)&\(\mu\)\\
\(1\)&\(I_0,\ L_0,\ S_1,\ A_1\)& \(W+1\)&\(3\)&\(\mu+4\)\\
\bottomrule
\end{tabular}
\end{center}
The first row uses all three \(A_0\)'s. Row three needs a fourth,
so we give its recipient a copy. One \(S_0\) goes unused.
In row four the weight is \(W-25+5+10+11=W+1\). Only \(S_1\)
adds to the filler's deduction. We have used three \(A_1\)'s,
two \(S_1\)'s and one \(L_1\), leaving one \(P_1\) and one \(Q_1\).
If \(\ell=1\), each can already take a bottom filler.

\medskip
\noindent\textbf{How to use the intermediate fillers.}
At \(1\le k<\ell\), three triples of the same kind give three bundles.
{\small
\[
\begin{array}{c@{\quad}l}
 \toprule
 \text{Triples used} & \text{Three bundles formed}\\
 \midrule
 P_k,\ P_{k+1},\ P_{k+1}
 & 3\ \text{of the form }(I_k,A_k,A_{k+1},A_{k+1})\\
 Q_k,\ Q_{k+1},\ Q_{k+1}
 & 2\ \text{of the form }(I_k,S_k,S_{k+1},L_{k+1})\\
 & 1\ \text{of the form }(I_k,L_k,S_{k+1},S_{k+1})\\
 \bottomrule
\end{array}
\]}
Each bundle has weight \(W\). For the \(P\) row, choose the group
whose deduction on \(A_k\) is one. Its deductions on the two
\(A_{k+1}\)'s are zero. The \(Q\) rows work for the other group by
the same parity calculation. The filler adds two to the deduction,
so each recipient gets exactly \(\mu\). A bottom filler \(B_k\) with
either \(P_k\) or \(Q_k\) has weight \(W\) and total deduction at most
three for \emph{both} groups.

\medskip
\noindent\textbf{Keeping the two groups balanced.}
For \(1\le k\le\ell-2\), we start level \(k\) with
\(c_{k-1}\) triples of each kind. Use them all as above. This takes
\(3c_k\) intermediate fillers since \(2c_{k-1}=c_k\). It also uses
\(c_k\) of the \(2c_k\) triples of each kind at level \(k+1\),
leaving \(c_k\) of each. The two groups receive equally many bundles.

If \(\ell\ge2\), we reach level \(\ell-1\) with \(c_{\ell-2}\)
triples of each kind. Put \(s=c_{\ell-1}\le2c_{\ell-2}\). Use
\(\lfloor s/2\rfloor\) of the \(P\)'s and \(\lceil s/2\rceil\) of
the \(Q\)'s to fill the \(3s\) intermediate bundles. At level \(\ell\)
there are \(2s\) triples of each kind, enough for both choices.
The \(2c_{\ell-2}-s\) triples left at level \(\ell-1\) and the
\(2s\) left at level \(\ell\) match the bottom fillers exactly.

For \(\ell\ge2\), each triple used with intermediate fillers at
level \(\ell-1\) gives three bundles to one group. The floor and
ceiling differ by at most one, so the group counts differ by at
most three. For \(\ell=1\), the first four rows gave two bundles
to each group.

The \(b\) bottom bundles and
\(\Delta\) singletons can go to either group. For \(\ell\ge2\),
each group has used at most \((n-b-\Delta+3)/2\le(n-1)/2\)
recipients since \(b\ge4\). For \(\ell=1\), each has used two of
three. Assign the remaining bundles in any order.

\medskip
\noindent\textbf{If the good is prescribed.}
Only row three needs to change. Its \(A_0\) is worth \(11\) to
group~1. Any positive good except an \(S_0\) is worth at least
\(11\). Use its copy in place of \(A_0\). If it is an \(I_0\) or
an \(A_1\), choose the originals in row three to avoid it.
There are three \(I_0\)'s and six \(A_1\)'s. If the prescribed good is
an \(S_0\), use it in row two. In row three replace \(A_0\) by a copy
of that \(S_0\) together with the unused \(S_0\). They are distinct goods worth \(8+8\) to group~1.
\end{proof}
\fi

\ifprices
\clearpage
\fancyfoot[L]{\lhtext{The AnyPrice share}}
\section{How many small budgets can be honored?}\label{app:aps}

Suppose each good has a price, all prices are nonnegative, and
they sum to one. An agent has a budget of \(1/r\). In any partition
into \(r\) bundles, one bundle must be affordable. The agent can
therefore afford their \(1\)-out-of-\(r\) share at \emph{any} prices.
Can all the agents receive what they can individually afford?

\subsection*{The AnyPrice share}

Let \(M\ne\varnothing\). For a budget \(b\in(0,1]\), the
\emph{AnyPrice share} of agent \(a\), introduced by Babaioff, Ezra
and Feige~\cite{aps}, is
\[
 \operatorname{APS}_a(b)=
 \min_{\substack{p_g\ge0\\ \sum_{g\in M}p_g=1}}\ 
 \max_{\substack{B\subseteq M\\ \sum_{g\in B}p_g\le b}} u_a(B).
\]
We have just proved the first inequality below. For the second,
set prices proportional to the agent's values. If all values vanish,
both inequalities hold with equality.
\[
       \mu_a^{(r)}\ \le\ \operatorname{APS}_a(1/r)
                    \ \le\ u_a(M)/r .
\]
For example, in Corollary~\ref{cor:ordinal} both ends equal one.
So the agents cannot all receive their AnyPrice shares, even though
their equal budgets add up to only \(1-h/r\).

\textbf{The question of Ezra and Garbuz.}
Fix \(0<\delta<1/2\). Let \(c^\star(\delta)\) be the supremum of
the numbers \(\kappa\in[0,1]\) such that every additive instance with
\[
      \sum_{a\in N} b_a < 1-\delta,\qquad
      0<b_a\le \kappa \quad(a\in N)
\]
admits a disjoint allocation giving each \(a\) at least
\(\operatorname{APS}_a(b_a)\). Ezra and Garbuz~\cite[Theorems~1 and~4]{ezra}
proved that, for all sufficiently small \(\delta>0\),
\[
    \frac{\delta^2}{2048\log(8/\delta)}
       \ \le\ c^\star(\delta)\ \le\ 13\delta .
\]
We can read off an improvement to the upper bound from the number
of agents we can leave out in Corollary~\ref{cor:ordinal}. Each
individual budget is \(1/r\), and the unassigned fraction is \(h/r\).
For \(h\ge1\) their ratio is \(1/h\).

\begin{proposition}\label{prop:agap}
As \(\delta\) tends to zero, \(c^\star(\delta)=O(\delta/\logs(1/\delta))\).
The examples can have equal budgets, two valuations and
\(\operatorname{APS}_a(1/r)=\mu_a^{(r)}=1\) for every agent.
\end{proposition}
\begin{proof}
Put \(T=\logs(1/\delta)\) and take \(\delta\) small enough that
\(h=\lfloor(T-4)/1332\rfloor\ge2\). We need \(h/r>\delta\).
Choose the largest integer strictly below \(h/\delta\), so that
\[
        r=\lceil h/\delta\rceil-1\ge h/\delta-1\ge1/\delta,
        \qquad 1332h\le T-4<\logs r-3 .
\]
Apply Corollary~\ref{cor:ordinal} with \(n=r-h\ge2\).
The budgets sum to \(n/r<1-\delta\) and every cap at least \(1/r\)
fails. Thus \(c^\star(\delta)\le 1/r\le\delta/(h-\delta)=O(\delta/T)\).
\end{proof}

\clearpage
\subsection*{What changes when we allow a fractional partition?}

With a single valuation, everyone can receive their ordinary MMS.
For the AnyPrice share we can improve the preceding bound even when
everyone has the same valuation. An agent can establish affordability
with a weighted collection of bundles.

Fix a common additive valuation \(v\). Consider all bundles \(B\)
with \(v(B)\ge1\). Let \(K\) be the maximum number of pairwise
disjoint such bundles. The fractional version has value
\[
 L=\max\left\{\sum_B x_B\,:\ x_B\ge0,\quad
                    \sum_{B\ni g}x_B\le1\quad(g\in M)\right\}.
\]
This is the \emph{proper} pattern linear program for bin covering.
Each bundle is a set, so no good occurs twice in one bundle.

If \(L=r\), every price vector of total price one satisfies
\[
        \sum_B x_B\sum_{g\in B}p_g
        =\sum_{g\in M}p_g\sum_{B\ni g}x_B\le1
\]
for an optimal solution \(x\). The weighted average price is at most
\(1/r\). Thus \(\operatorname{APS}(1/r)\ge1\). This is the
fractional characterization of Babaioff, Ezra and
Feige~\cite[Definition~3.1 and Proposition~3.2]{aps} in the direction
we need. If \(K<r\), the ordinary \(r\)-bundle share is strictly
below one. An actual partition would require \(r\) disjoint bundles.

\begin{proposition}\label{prop:stronger}
For \(F(x)=\sqrt{\ln x/\ln\ln x}\) and \(\delta\) tending to zero,
\[
          \limsup_{\delta\downarrow0}
           \frac{c^\star(\delta)F(1/\delta)}{\delta}\ \le\ 8 .
\]
The bound holds even if we restrict the definition to equal budgets
and one common additive valuation with distinct rational values
arbitrarily close to \(1/3\).
\end{proposition}
\begin{proof}
Ripatti~\cite[Corollary~10]{ripatti} constructs, for every sufficiently
large integer \(r\), a bin covering instance on \(3r\) items with
\[
         L=r,\qquad r-K=\bigl(1/8+o(1)\bigr)F(3r).
\]
Use the item sizes as the common values. Give \(n=r-h\) agents
budgets of \(1/r\). We need \(h>\delta r\) to satisfy the strict budget
condition and \(h<r-K\) to leave more agents than disjoint bundles.

Fix \(0<\theta<1/8\) and put
\[
 r=\left\lfloor\frac{\theta F(1/\delta)}{\delta}\right\rfloor,
 \qquad h=\lfloor\delta r\rfloor+1 .
\]
Then \(h/F(1/\delta)\to\theta\) and \(F(3r)/F(1/\delta)\to1\),
since \(\ln(3r)=\ln(1/\delta)+O(\ln\ln(1/\delta))\).
Both strict inequalities hold for all sufficiently small \(\delta\),
with \(n\ge2\). Thus \(c^\star(\delta)\le1/r\). The limsup is at most
\(1/\theta\) for every such \(\theta\). Let \(\theta\) increase to \(1/8\).
\end{proof}

With \(r\) agents and equal budgets \(1/r\), these same examples
need at least \(r-K\) copies to give everyone their AnyPrice share.
Indeed, discarding at most one bundle per copy leaves disjoint bundles
worth at least one. The ordinary MMS still needs no copies. This is
why the bin covering bound alone gives no stronger lower bound in
Theorem~\ref{thm:main}.
\fi

\clearpage
\fancyfoot[L]{\lhtext{References}}
\begingroup
\fontsize{9.7}{11.5}\selectfont
\raggedright

\endgroup
\end{document}